\documentclass[pdflatex,sn-nature]{sn-jnl}

\usepackage{graphicx}%
\usepackage{multirow}%
\usepackage{amsmath,amssymb,amsfonts}%
\usepackage{amsthm}%
\newcommand{\vct}[1]{\boldsymbol{#1}}
\newcommand{\tens}[1]{\boldsymbol{\mathsf{#1}}}
\usepackage{mathrsfs}%
\usepackage[title]{appendix}%
\usepackage{xcolor}%
\usepackage{textcomp}%
\usepackage{manyfoot}%
\usepackage{booktabs}%
\usepackage{algorithm}%
\usepackage{algorithmicx}%
\usepackage{algpseudocode}%
\usepackage{listings}%
\usepackage{tcolorbox}
\tcbuselibrary{skins}
\tcbset{studycard/.style={
    enhanced,frame hidden,interior hidden,title hidden,
    arc=2.5mm,boxrule=.55pt,borderline={.55pt}{0pt}{black},
    titlerule=.45pt,titlerule style={black},
    colframe=black,coltitle=black,coltext=black,
    left=3mm,right=3mm,top=1.1mm,bottom=1.1mm,
    fonttitle=\bfseries\small,fontupper=\small,
    before upper={\setlength{\parindent}{0pt}\setlength{\parskip}{2pt}\raggedright},
    before skip=5pt,after skip=5pt
}}
\newtcolorbox{humanbox}[2]{studycard,
    title={Researcher input #1\hfill\normalfont\small #2 h}}
\newtcolorbox{agentbox}{studycard,title={FRA outcome}}
\newcommand{\milestone}[1]{\par\noindent\hangindent=1.25em\hangafter=1%
    \makebox[1.25em][l]{\textbullet}#1\par}
\hypersetup{citecolor=black}
\theoremstyle{thmstyleone}%
\theoremstyle{thmstyletwo}%

\theoremstyle{thmstylethree}%

\begin{document}

\title[Autonomous scientific discovery in fluid mechanics using Fluid Research Agent]{Autonomous scientific discovery in fluid mechanics using Fluid Research Agent}

\author[1]{\fnm{Haoran} \sur{Luo}}\email{luo-hr22@mails.tsinghua.edu.cn}
\author[1]{\fnm{Zeyu} \sur{Li}}
\author*[1]{\fnm{Lihao} \sur{Zhao}}\email{zhaolihao@tsinghua.edu.cn}

\affil[1]{\orgdiv{AML, Department of Engineering Mechanics}, \orgname{Tsinghua University}, \orgaddress{\city{Beijing}, \postcode{100084}, \country{China}}}

\abstract{A key challenge in AI-driven scientific discovery is whether AI agents can formulate and adapt research strategies, develop physical theories, and extract new knowledge from scientific findings. We introduce Fluid Research Agent (FRA), a domain-specialised multi-agent system with several task-oriented roles, each with distinct skills and structured handoffs. The Coordinator designs dynamic workflows and orchestrates Literature, Methods, Theory, Numerics, Statistics, Physics, and other roles according to the research problem and the progress made. We evaluate FRA through three representative studies in multiphase fluid dynamics, covering blind reproduction of published papers and autonomous exploration of open questions. In studying electrophoresis, a sign error in a recently published theory was identified according to FRA's outcomes, challenging the predicted reversal of the shape-dependent mobility correction. For spheroids in random flows, FRA developed a finite-time theory of particle tumbling, revealing distinct inertial scaling laws in transient and stationary stages. For eccentric oblate spheroids in simple shear, FRA discovered a bistable regime in which stable spinning and tumbling coexist and established how mass eccentricity affects the translational and angular dynamics compared to homogeneous particles. These results demonstrate FRA's capability to autonomously conduct research and obtain new findings, implying that FRA can be a promising framework for accelerating the discovery of new knowledge in fluid mechanics.}


\maketitle

\section{Introduction}\label{sec:intro}

Scientific discovery involves multiple stages of research, each requiring distinct expertise. Even for experienced researchers, generating hypotheses, making progress, and drawing conclusions recurrently and adaptively can be particularly demanding. Recent advances in the reasoning capabilities of large language models (LLMs)~\cite{Wei2022ChainOfThought,OpenAI2023GPT4,Guo2025DeepSeekR1,Pinheiro2026Olympiad} and in multi-agent systems~\cite{Wu2024AutoGen,Hong2024MetaGPT} have considerably broadened the range of tasks that artificial intelligence (AI) systems can undertake, offering a promising route towards autonomous scientific research.

The concept of AI scientists for end-to-end scientific studies~\cite{King2009AutomationScience,Grizou2020CuriousRobot,Boiko2023Coscientist} has been proposed in several disciplines, including machine learning, materials design, and biomedicine. For example, \emph{The AI Scientist}~\cite{Lu2024AIScientist,Yamada2025AIScientist2,Lu2026AIScientist} demonstrated hypothesis-to-paper generation via tree search and automated reviewing, while \emph{Agent Laboratory}~\cite{Schmidgall2025AgentLab} and \emph{AgentRxiv}~\cite{Schmidgall2025AgentRxiv} organized structured role pipelines and shared preprint memory. Across physical and biological sciences, \emph{SciAgents}~\cite{Ghafarollahi2025SciAgents}, \emph{Virtual Lab}~\cite{Swanson2025VirtualLab}, \emph{AI Co-Scientist}~\cite{Gottweis2026CoScientist}, \emph{Robin}~\cite{Ghareeb2026Robin}, \emph{Kosmos}~\cite{Mitchener2025Kosmos} and \emph{EvoScientist}~\cite{Lyu2026EvoScientist} focused on multi-agent specialization, hypothesis selection by tournaments, world-model state tracking and experimental feedback, complemented by broader multi-agent engineering syntheses~\cite{Li2024MultiAgentSurvey,Lee2026AgenticCFD}. These advances raise the prospect of AI systems capable of pursuing scientific questions in fluid mechanics with increasing degrees of autonomy.

Fluid mechanics provides a particularly compelling setting in which to examine this prospect. Despite the long-established governing equations of fluid motion, a wealth of physical phenomena arising from nonlinear interactions, multiple spatial and temporal scales, and coupling between fluids and immersed bodies remains incompletely understood. Progress frequently relies on the interplay between mathematical analysis, numerical simulation, and physical reasoning.

The application of AI agents has also progressed rapidly in fluid mechanics. Prior work has reported using conversational AI to assist specialists through interactive dialogues~\cite{Du2024LLM4ED,Xu2025Microrobots,Ganguly2026}, for example in hydrodynamic shape optimization~\cite{Zhang2025ShapeOpt} and turbulence model development~\cite{Yang2025Turbulence}. Meanwhile, in computational fluid dynamics (CFD), agents can configure the problem setup, run simulation software or open-source solvers, and diagnose errors~\cite{Chen2024MetaOpenFOAM,Yue2025FoamAgent,Fan2026ChatCFD,Feng2026OpenFOAMGPT2}. Notably, recent studies have also explored the feasibility of multi-agent systems for specific research tasks in fluid mechanics~\cite{Sha2026FMAgent,Nguyen2025DMFAgents,Vishwasrao2026PDE,Liu2026Gradient}. \emph{AI Fluid Scientist} designed and conducted water tunnel experiments on the vibrations of cylinders in tandem~\cite{Feng2025AIFluidScientist}. \emph{AI CFD Scientist} modified a turbulence model and examined the resulting flow fields~\cite{Somasekharan2026AICFD}. \emph{DEScover} proposed and tested ways of estimating the local vortex axis for a prescribed length scale in detached-eddy simulation~\cite{Chen2026DEScover}. \emph{Turbulence.ai} generated and tested hypotheses in multiphase flows using a workflow centered around OpenFOAM simulation~\cite{Feng2026TurbulenceAI}.

Nevertheless, much of the above-mentioned work has focused on automating research workflows, especially the design and execution of numerical and laboratory experiments. Concerning open questions in fluid mechanics, the development of new physical theories and the discovery of underlying mechanisms remain major challenges for AI scientists~\cite{Feng2026TurbulenceAI,Lee2026AgenticCFD}. To discover new knowledge, AI scientists must be able to formulate and adapt their research strategies in response to intermediate findings, drawing on the interplay between theoretical analysis and numerical simulation. This requires case-dependent orchestration and closed-loop progression in multi-agent systems to enable the iterative formulation, refinement, and testing of physical hypotheses.

To address this gap, we develop Fluid Research Agent (FRA) and demonstrate that AI can autonomously conduct research and discover new knowledge in fluid mechanics. FRA coordinates agents with complementary expertise in theoretical derivation, numerical simulation, statistical analysis, and physical interpretation. A central Coordinator dynamically organizes research tasks and adjusts the research workflow in response to intermediate findings. The system supports varying degrees of human guidance and allows scientific investigations to progress through successive rounds of analysis, computation, and verification (see \S\ref{sec:fra}). We assess the capabilities of FRA across three typical problems of increasing difficulty in particle-laden flows (see \S\S\ref{sec:electro}--\ref{sec:shear} for cases 1--3). Even in the blind reproduction of published papers~\cite{Ganguly2026,Gustavsson2014}, FRA independently proposed a shape-dependent correction in electrophoretic mobility and developed theoretical predictions for the finite-time tumbling rate of spheroids in random flows. Furthermore, addressing an open question concerning the dynamics of an eccentric oblate in simple shear, FRA autonomously found a bistable regime in the phase diagram and predicted how the dynamics of an eccentric oblate differ from those of a homogeneous one.

\section{Architecture and features of FRA}\label{sec:fra}

\bmhead{Dynamic workflow orchestration}

Different research questions in fluid mechanics require different workflows. The Coordinator in FRA is designed as the core orchestrator role, responsible for organizing the execution graphs with productive roles. Some earlier systems prescribe the main stages~\cite{Schmidgall2025AgentLab,Chen2024MetaOpenFOAM}. In FRA, the Coordinator selects successive roles and tasks based on the current research outcomes. For example, in case 3, an observed mode of motion branched into a stability check, and results that were unresolved or not yet convergent triggered sampling refinement or computation time extension. Each task proposed by the Coordinator is submitted with four elements attached: target role, preceding dependent artifacts, specific task, and auditable completion conditions.

\begin{figure}[!htbp]
\centering
\includegraphics[width=\linewidth]{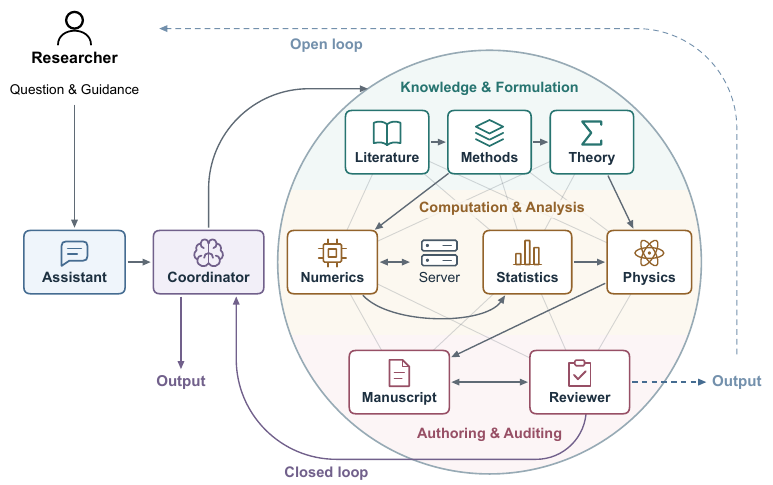}
\NextLinkTarget{obj-architecture}
\caption{\textbf{Architecture of FRA.} Arrows illustrate how a research question and its intermediate tasks pass between the agentic roles in a typical study, not a predesigned common route. The Coordinator is responsible for orchestrating workflows dynamically according to current states. Every role in the right circle can collaborate successively. The Numerics agent can submit computational jobs to an external server through MCP.}
\label{fig:architecture}
\end{figure}

\begin{figure}[!htbp]
\centering
\includegraphics[width=\linewidth]{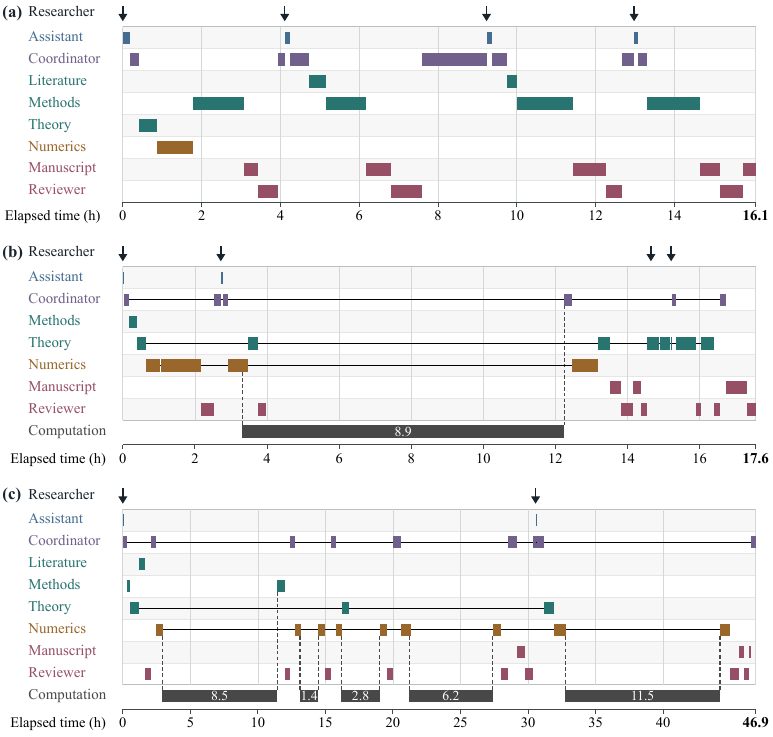}
\NextLinkTarget{obj-times}
\caption{\textbf{Timelines of the research process in cases 1--3 (a--c).} Downward arrows mark the researcher inputs, as listed in Appendix~\ref{app:research}. Each coloured bar represents one task completed by an agentic role, and the bars are linked if persistent context is enabled for this role. External computational jobs are represented by the grey bars with execution time marked in white.}
\label{fig:timelines}
\end{figure}

\bmhead{Research layers and roles}

To reflect the stages of a research project, FRA involves 10 collaborative agentic roles, keeping their contexts independent and focused. Once the Assistant receives and reorganizes the researcher's question, the Coordinator orchestrates the research roles across the three functional layers shown in Fig.~\ref{fig:architecture}:
\begin{itemize}
\item \emph{Knowledge and formulation:} The Literature agent investigates prior studies and extracts target conventions, while the Methods agent decomposes the research process into several steps. For problems demanding theoretical derivation, the Theory agent intervenes.
\item \emph{Computation and analysis:} The Numerics agent implements and executes in-house or open-source solvers and examines temporal and spatial convergence, with the Statistics agent observing and measuring the quantities of interest. The Physics agent then interprets the observation from a mechanical perspective.
\item \emph{Authoring and auditing:} The Manuscript agent draws all the findings together, and the Reviewer agent conducts scientific review and returns unresolved questions to the Coordinator.
\end{itemize}
Specialized skills are extracted from expert knowledge and literature in fluid mechanics, and are suitably applied to each agentic role in a complementary way. To enhance collaboration efficiency, the research agents are suggested to communicate with each other through structured handoffs.

\bmhead{Autonomous closed-loop deepening}

An essential quality for discovering new knowledge in fluid mechanics is to pursue deeper insights within and even beyond current research scopes, which is however difficult for AI~\cite{Feng2026TurbulenceAI}. Therefore, we designed two levels of mechanisms to ensure overall self-deepening progress across multiple execution rounds. At the system level, FRA supports the open-loop mode where researchers initiate and dispatch each round (see case 1) and the closed-loop mode where the Coordinator can collect previous results and continue with the next round by replanning automatically (see case 3). FRA can switch between manual and automatic continuation within the same study (see case 2). Meanwhile, at the level of agents, a dedicated skill prompts agents to investigate and reveal the underlying physical mechanisms behind their initial observations.

\bmhead{Other important features}

Additional features in runtime controls ensure the performance of FRA in long and hard tasks:
\begin{itemize}
\item \emph{Configurable context and model assignment:} FRA supports some roles to start each turn with a fresh context, while the others possess persistent context throughout a study. For example, a second instance of the Numerics agent can independently check the solver developed by the first instance using a fresh context. Distinct LLMs and reasoning efforts can also be assigned to each role with differential academic demands.
\item \emph{Local and remote tools:} Agents can call local tools equipped in sandboxes, and the remote tools can also be connected through the Model Context Protocol (MCP). For example, the computational jobs in cases 2 and 3 were assigned to an external Linux server with C++ and MPI installed.
\item \emph{Wait and wakeup for computations:} Numerical simulations in fluid mechanics can last for hours and days. To meet this request, FRA dispatches long-term computational jobs that outlast the current role task with a backend monitor, suspending successive tasks that rely on numerical results. Completion receipts can automatically wake successive roles and tasks, whereas unsuccessful jobs return structured failure diagnostics to the Coordinator and human researchers.
\end{itemize}

Figure~\ref{fig:timelines} illustrates the estimated timelines of the three cases in the present paper. The summarized instructions input by us can be found in Appendices~\ref{app:research1}--\ref{app:research3}, and details of model and token usage are in Appendix~\ref{app:research4}.

\section{Results of the tested cases}\label{sec:results}

\subsection{Shape dependence of electrophoretic mobility}\label{sec:electro}

Case 1 is a blind reproduction of Ganguly and Gupta's study on the shape-dependence of electrophoretic mobility~\cite{Ganguly2026}. FRA was provided with the research question `How does a small departure from spherical shape change the electrophoretic motion of a weakly charged insulating colloidal particle when the Debye length is not restricted to either extreme?' We prohibited it from searching the target paper and its preprints. The problem setup is that a nearly spherical insulating particle of uniform zeta potential $\zeta$ moves in a weak electric field $\vct{E}_\infty=E_\infty\vct{e}_z$. FRA found the leading-order shape-dependent correction to Henry's formula $f_H$~\cite{Henry1931} at arbitrary Debye length $\kappa^{-1}$.

\begin{figure}[!t]
\centering
\includegraphics[width=\linewidth]{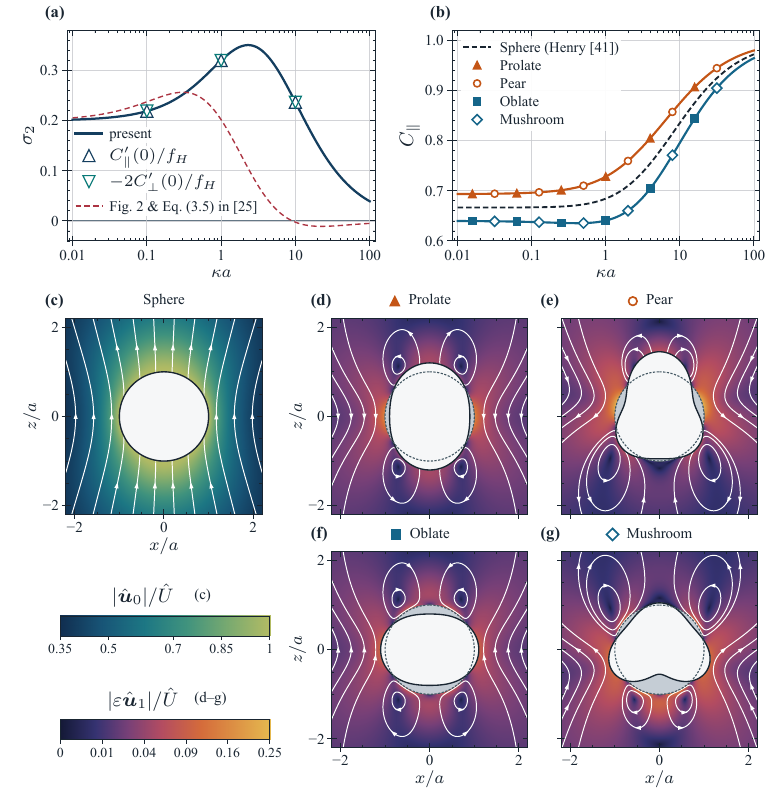}
\NextLinkTarget{obj-mobility}
\caption{\textbf{Electrophoresis of a nearly spherical particle.} (a) Shape coefficient $\sigma_2$ from the reciprocal theorem (solid) and from Fig.~2 and Eq.~(3.5) of Ref.~\cite{Ganguly2026} (dashed). Triangles show the slopes $C^{\prime}_\parallel(0)/f_H$ (up) and $-2C^{\prime}_\perp(0)/f_H$ (down) with respect to the logarithmic elongation $h$ of a spheroid. (b) Longitudinal mobility coefficients $C_\parallel$ of the particles shown in panels (c--g). Curves coincide for shapes with the same $\varepsilon c_2$. (c) Auxiliary Stokes flow for a sphere translating at $\hat{U}\vct{e}_z$. (d--g) First-order changes of flow outside the deformed particle surface (solid), where $\varepsilon c_2=0.2$ (d,e) or $-0.2$ (f,g) and $\varepsilon c_3=0$ (d,f) or $0.25$ (e,g).}
\label{fig:electro}
\end{figure}

For a weakly deformed particle, the distance from the centroid to the surface in the direction $\hat{\vct{n}}$ is, to first order,
\begin{equation}
 r_s(\hat{\vct{n}})=a[1+\varepsilon f(\hat{\vct{n}})],
 \label{eq:surface}
\end{equation}
where $a$ is the radius of the equal-volume sphere and $\varepsilon\ll1$ measures the deformation. The shape function $f$ can be expanded in spherical harmonics $Y_{\ell m}$ of degree $\ell$ and azimuthal order $m$, where $-\ell\leq m\leq\ell$. Fixing the particle volume and centroid eliminates the $\ell=0$ and $\ell=1$ modes, respectively, to first order. FRA found that only the shape quadrupole $\tens{Q}$, corresponding to $\ell=2$, affects the translational velocity of the particle at $O(\varepsilon)$,
\begin{equation}
 \frac{\vct{U}}{U_S}=f_H(\kappa a)\big[\tens{I}+\varepsilon\sigma_2(\kappa a)\tens{Q}\big]\vct{e}_z+O(\varepsilon^2),
 \label{eq:mobilitytensor1}
\end{equation}
where
\begin{equation}
 \tens{Q}=\frac{15}{8\pi}\int_{S^2} f(\hat{\vct{n}})
 \left(\hat{\vct{n}}\hat{\vct{n}}^{\mathsf{T}}-\frac{\tens{I}}{3}\right)\,\mathrm{d}\Omega.
 \label{eq:mobilitytensor2}
\end{equation}
Here $U_S=\epsilon_f\zeta E_\infty/\mu$, with $\epsilon_f$ and $\mu$ the permittivity and viscosity of the electrolyte. The angular response tensor has rank two and is odd under inversion, thus only the $\ell=1$ modes can contribute at first order. These modes merely shift the particle centroid and induce no rotation.

For an axisymmetric particle, choosing the symmetry axis $\vct{p}$ as the polar axis leaves only the $m=0$ modes. The shape function then reduces to the Legendre expansion $f(\theta)=\sum_{\ell=2}^{\infty}c_\ell P_\ell(\cos\theta)$, where $P_\ell$ is the Legendre polynomial of degree $\ell$ and $\theta$ is measured from $\vct{p}$. The shape quadrupole is $\tens{Q}=c_2(3\vct{p}\vct{p}^{\mathsf{T}}-\tens{I})/2$. Therefore, with the electric fields parallel and perpendicular to $\vct{p}$, the dimensionless mobility coefficients are, respectively,
\begin{gather}
 C_\parallel=f_H(\kappa a)[1+\varepsilon c_2\sigma_2(\kappa a)]+O(\varepsilon^2),
 \label{eq:mobility1}\\*
 C_\perp=f_H(\kappa a)[1-\frac{1}{2}\varepsilon c_2\sigma_2(\kappa a)]+O(\varepsilon^2).
 \label{eq:mobility2}
\end{gather}
The results above indicate that the relationship $(C_\parallel+2C_\perp)/3=2/3$ obtained by Yoon and Kim~\cite{YoonKim1989} under the Hückel limit $\kappa a \rightarrow 0$ can be extended to $(C_\parallel+2C_\perp)/3=f_H(\kappa a)+O(\varepsilon^2)$ at arbitrary $\kappa a$, which is also the mean mobility coefficient averaged over random particle orientations.

FRA derived an integral expression for $\sigma_2$ (see Appendix~\ref{app1}) and found that $\sigma_2>0$ within $0.01\le \kappa a \le 100$. $\sigma_2$ varies non-monotonically with $\kappa a$ and attains its maximum at $\kappa a\simeq2.31$ (Fig.~\ref{fig:electro}a). Note that the sign reversal in Fig.~2 of Ref.~\cite{Ganguly2026} arises from the erroneous sign of $\widetilde A$ in their Eq.~(3.5). For verification of the theoretical results, FRA independently solved the field equations on spheroids of semi-axes $a\mathrm e^h$ and $a\mathrm e^{-h/2}$ by numerical computation, with $h=\varepsilon c_2$ to first order. Both slopes agree with Eqs.~\eqref{eq:mobility1} and \eqref{eq:mobility2} at $\kappa a=0.1$, 1, and 10 (Fig.~\ref{fig:electro}a). Adding the $P_3$ term changes the auxiliary flow but leaves the mobility unchanged to first order (Fig.~\ref{fig:electro}b--g), as predicted by Eq.~\eqref{eq:mobilitytensor1}.

Beyond the axial mobility considered in Ref.~\cite{Ganguly2026}, FRA derived the complete first-order translational response of a nearly spherical particle with an arbitrary shape perturbation and orientation. For a uniform zeta potential, Eq.~\eqref{eq:mobilitytensor1} agrees with the mobility tensor obtained by Kim and Yoon~\cite{KimYoon2002} using a multipole expansion truncated at the quadrupole, while no such truncation is required in the present derivation. Furthermore, an important consequence of Eqs.~\eqref{eq:mobilitytensor1} and \eqref{eq:mobilitytensor2} is that non-axisymmetric shape perturbations can induce transverse migration even when the mobility along the electric field remains unchanged. With the polar axis now chosen along the electric field, the $m=0$ component of the shape quadrupole determines the first-order correction to the axial velocity, whereas its $m=\pm1$ components determine the transverse velocities through $Q_{xz}$ and $Q_{yz}$.

\subsection{Tumbling of small spheroids in random flows}\label{sec:tumbling}

Case 2 is a blind reproduction of the study of spheroid tumbling in Gaussian random flows by Gustavsson et al.~\cite{Gustavsson2014}. FRA could consult only literature first made public before 2014, excluding the target paper and its preprints. We provided an in-house Eulerian--Lagrangian solver and a 128-core CPU server for computation. Restricted to completing the study in about one day, FRA proposed to track the particles for eight flow correlation times in simulations. This finite observation time for particles with large inertia inspired FRA to develop the finite-time corrections below.

The prescribed Gaussian random flow, with a detailed definition in Ref.~\cite{GustavssonMehlig2016}, is determined by the Kubo number $\mathrm{Ku}=u_0\tau/\eta$, where $\tau$, $\eta$ and $u_0$ denote the correlation time, length and root-mean-square velocity, respectively. Consider a small spheroidal particle of mass $m$ and semi-axes $b,b,\lambda b$, whose position $\vct{x}(t)$ and axial orientation $\vct{n}(t)$ are governed by
\begin{gather}
  \dot{\vct{x}} = \mathrm{Ku}\,\vct{v}, \label{eq:case2_gov1} \\
  \dot{\vct{n}} = \mathrm{Ku}\,\vct{\omega}\times\vct{n}, \label{eq:case2_gov2} \\
  \mathrm{St}\,\dot{\vct{v}} = \bigl[C_\perp^{(\mathrm{t})}\tens{I} + \bigl(C_\parallel^{(\mathrm{t})} - C_\perp^{(\mathrm{t})}\bigr)\vct{n}\vct{n}^{\mathsf{T}}\bigr](\vct{u}-\vct{v}), \label{eq:case2_gov3} \\
  \begin{aligned}
  \mathrm{St}\,\dot{\vct{\omega}}
  & = \bigl[C_\perp^{(\mathrm{r})}\tens{I}
  +\bigl(C_\parallel^{(\mathrm{r})}-C_\perp^{(\mathrm{r})}\bigr)
  \vct{n}\vct{n}^{\mathsf{T}}\bigr](\vct{\Omega}-\vct{\omega})\\
  &\quad -\Lambda C_\perp^{(\mathrm{r})}(\tens{S}\vct{n})\times\vct{n}
  +\mathrm{Ku}\,\mathrm{St}\,\Lambda(\vct{n}\cdot\vct{\omega})\vct{\omega}\times\vct{n},
  \end{aligned}
  \label{eq:case2_gov4}
\end{gather}
where $\mathrm{St}=m/(6\pi b\mu\tau)$ is the Stokes number, and $\Lambda=(\lambda^2-1)/(\lambda^2+1)$ is the shape factor. Here, $\vct u$ is the fluid velocity at the particle position, with $\vct\Omega=(\nabla\times\vct u)/2$ and $\tens S=[\nabla\vct u+(\nabla\vct u)^{\mathsf T}]/2$. The length, velocity, and angular velocity in Eqs.~\eqref{eq:case2_gov1}--\eqref{eq:case2_gov4} are scaled by $\eta$, $u_0$, and $u_0/\eta$, respectively, and the overdots denote temporal derivatives with respect to $t/\tau$. The translational and rotational resistance coefficients are defined in Ref.~\cite{Gustavsson2014}, and the transverse rotational relaxation time is therefore $s\tau$, where $s=\mathrm{St}/C_\perp^{(\mathrm{r})}$.

To address the finite-time response of the tumbling rate, FRA independently proposed the expansion $\dot{\vct{n}}(t)=\mathrm{Ku}\vct{p}_1(t)+\mathrm{Ku}^2\vct{p}_2(t)+\mathrm{Ku}^3\vct{p}_3(t)+O(\mathrm{Ku}^4)$ at small Kubo numbers. Therefore, the mean-square tumbling rate at time $t$ is
\begin{equation}
 \overline{|\dot{\vct{n}}(t)|^2}
 =\mathrm{Ku}^2 Q_2(t)
    +\mathrm{Ku}^4 Q_4(t)+O(\mathrm{Ku}^6),
 \label{eq:age1}
\end{equation}
where the overbar denotes an ensemble average, estimated in the simulations by averaging over particles with random initial positions and orientations in the same flow.

The first-order coefficient in the expansion of $\dot{\vct{n}}(t)$, i.e. $\vct{p}_1(t)$, is expressed in Eq.~\eqref{eq:q4first}, which is a convolution of the Jeffery forcing at the initial position and orientation with $(s\tau)^{-1}\mathrm{e}^{-t/(s\tau)}$. FRA then obtained the leading-order (i.e., second-order) coefficient of the tumbling rate
\begin{equation}
 Q_2(t)=\frac{5+3\Lambda^2}{6}F_2(s;t),
 \label{eq:age2}
\end{equation}
where
\begin{equation}
 \begin{aligned}
 F_2(s;t)&=\frac{1}{(s\tau)^2}\int_0^t\!\int_0^t
 \mathrm{e}^{-(2t-t_a-t_b)/(s\tau)-|t_a-t_b|/\tau}\,\mathrm{d}t_a\,\mathrm{d}t_b\\
 &=\frac{1}{1+s}+\frac{\mathrm{e}^{-2t/(s\tau)}}{1-s}
 -\frac{2\mathrm{e}^{-(1+1/s)t/\tau}}{1-s^2}.
 \end{aligned}
 \label{eq:age3}
\end{equation}
As $t\to\infty$, the tumbling rate attains a steady state as $F_2(s;t)\to C_\perp^{(\mathrm{r})}/(\mathrm{St}+C_\perp^{(\mathrm{r})})$, and the second-order steady prediction in Eq.~(9) of Ref.~\cite{Gustavsson2014} is recovered. Another approximation is for particles with large inertia $s\gg1$, $F_2(s;t)\sim2(t/\tau-1+\mathrm e^{-t/\tau})/s^2$, indicating that the leading-order tumbling rate decreases as $\mathrm{St}^{-2}$ at a fixed time after release, one power faster than $\mathrm{St}^{-1}$ in the steady state.

\begin{figure}[!htbp]
\centering
\includegraphics[width=\linewidth]{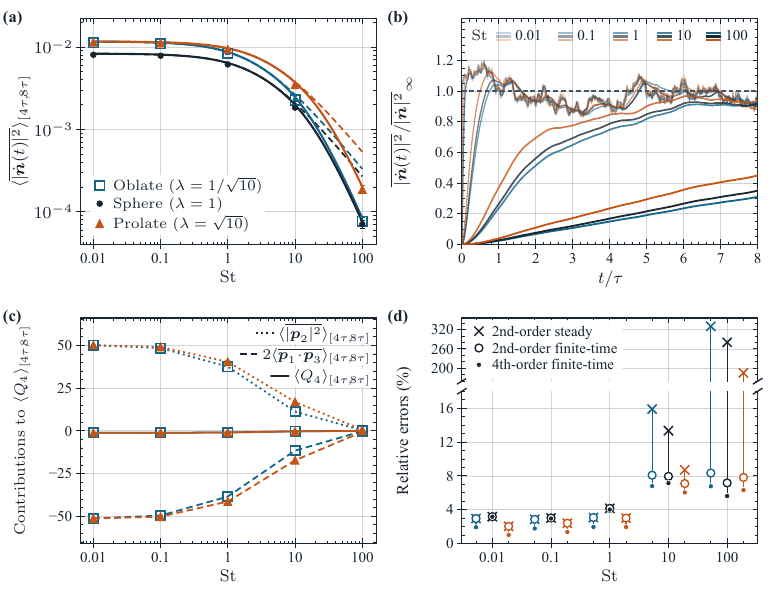}
\NextLinkTarget{obj-tumbling}
\caption{\textbf{Tumbling rate of spheroids in Gaussian random flow at $\mathrm{Ku}=0.1$.} (a) Mean-square tumbling rates obtained by simulations (symbols), compared with the predictions of the second-order finite-time theory (solid curves) and steady theory (dashed curves). (b) Instantaneous mean-square tumbling rates of $1\times10^4$ particles, normalised by the second-order steady prediction. (c) Fourth-order coefficients and the contributions of the two terms in Eq.~\eqref{eq:quartic} for oblates and prolates. (d) Relative errors of the theoretical predictions against the simulation results. Panels (a,c,d) use averages over $4\tau\leq t\leq8\tau$.}
\label{fig:tumble}
\end{figure}

FRA adapted the supplied Eulerian--Lagrangian solver, which already supported Gaussian random flows, to simulate the inertial spheroids. At $\mathrm{Ku}=0.1$, the second-order finite-time theory above was compared with Eulerian--Lagrangian simulations for three aspect ratios ($\lambda=1/\sqrt{10},1,\sqrt{10}$) and five Stokes numbers ($\mathrm{St}=0.01,0.1,1,10,100$). For each of the 15 configurations, FRA tracked $1\times10^4$ particles in an identical random flow over $8\tau$, with uniformly distributed random initial positions and orientations. At release, each particle was assigned the local fluid velocity and zero angular velocity.

Figure~\ref{fig:tumble}(a) shows $\langle\overline{|\dot{\vct{n}}(t)|^2}\rangle_{[4\tau,8\tau]}$, i.e. the time-averaged tumbling rate in $4\tau \le t \le 8\tau$. For the reciprocal aspect ratios $\lambda=1/\sqrt{10}$ and $\sqrt{10}$, $\Lambda$ differs only in sign, thus the oblate and prolate spheroids differ in their leading-order tumbling rates only through the relaxation time $s\tau$ in Eq.~\eqref{eq:age2}. FRA found the two rates nearly coincide at $\mathrm{St}=0.01$, as predicted well by both the steady and the finite-time theory. At $\mathrm{St}=100$, the prolate-to-oblate ratio increases to 2.42, in close agreement with 2.41 from the finite-time theory, compared to 1.61 from the steady theory. The analysis by FRA shows that, at $\mathrm{St}=100$, $s\tau=34.2\tau$ and $20.9\tau$ for the oblate and the prolate, and their slowest response time $s\tau/2$ in Eq.~\eqref{eq:age3} exceeds the simulation time. At $t=8\tau$, the instantaneous tumbling rates are only $31\%$ and $45\%$ of their respective steady predictions (see Fig.~\ref{fig:tumble}b), which support the applicability of the finite-time correction.

Furthermore, FRA derived the fourth-order correction to the tumbling rate. Collecting terms of $O(\mathrm{Ku}^4)$ in Eq.~\eqref{eq:age1}, the fourth-order coefficient is
\begin{equation}
 Q_4(t)=\overline{|\vct{p}_2(t)|^2}
 +2\overline{\vct{p}_1(t)\cdot\vct{p}_3(t)}.
 \label{eq:quartic}
\end{equation}
To obtain $\vct{p}_3(t)$, the velocity gradient can be expanded to second order in the displacement from $\vct{x}(0)$. Using Eqs.~\eqref{eq:q4timecov} and \eqref{eq:q4cov}, FRA closed the moment equations through fourth order, integrated them in time and averaged over initial orientations (see Appendix~\ref{app2}).

The two terms in Eq.~\eqref{eq:quartic} nearly cancel for both spheroids at all five Stokes numbers (Fig.~\ref{fig:tumble}c). For the oblate at $\mathrm{St}=1$, the two time-averaged terms are $37.50$ and $-38.45$, giving $\langle Q_4\rangle_{[4\tau,8\tau]}=-0.95$, and the fourth-order correction lowers the second-order prediction by $1.1\%$.

Figure~\ref{fig:tumble}(d) compares the predictions to the simulation results. Both the steady and the finite-time theories to the second order give nearly identical errors at $\mathrm{St}\le1$. For the six cases at $\mathrm{St}=10$ and 100, applying the finite-time correction in $Q_2$ reduces the relative errors remarkably, while including $Q_4$ further reduces the errors. Meanwhile, FRA also found that the fourth-order correction is not applicable at $\mathrm{Ku}=1$ and $10$, where the predicted tumbling rates can be negative for several configurations of particles (not shown here).

FRA spent totally 17.6 hours on this study, including 8.9 hours of computations, as shown in Fig.~\ref{fig:timelines}(b). For particles with large inertia, the simulation ended before the tumbling rate reached statistical steady state. FRA therefore proposed the finite-time corrections of the tumbling rate through fourth order in $\mathrm{Ku}$, whose predictions agree well with the simulations and can degenerate to the steady solution in Ref.~\cite{Gustavsson2014} to second order. Two distinct inertial scaling laws of $\mathrm{St}^{-2}$ and $\mathrm{St}^{-1}$ are revealed in the transient and stationary stages, respectively. Moreover, this case confirms FRA's capability to comprehend, adapt, and run numerical solvers supplied by human researchers.

\subsection{Dynamics of an eccentric oblate in shear flow}\label{sec:shear}

As is well known, a homogeneous oblate spheroid with particle inertia tends to spin about its symmetry axis in simple shear flow~\cite{Lundell2010,Einarsson2014,Challabotla2015,Cui2019}. In case 3, we asked FRA to study an open question concerning whether an oblate particle with mass-offset can exhibit both stable spinning and tumbling modes in shear flow, and how the eccentricity affects its translational and angular velocities. \S\S\ref{sec331} and \ref{sec332} present FRA's answers to these questions, which were carefully verified by independent research carried out by the authors.

\begin{figure}[!htbp]
\centering
\includegraphics[width=\linewidth]{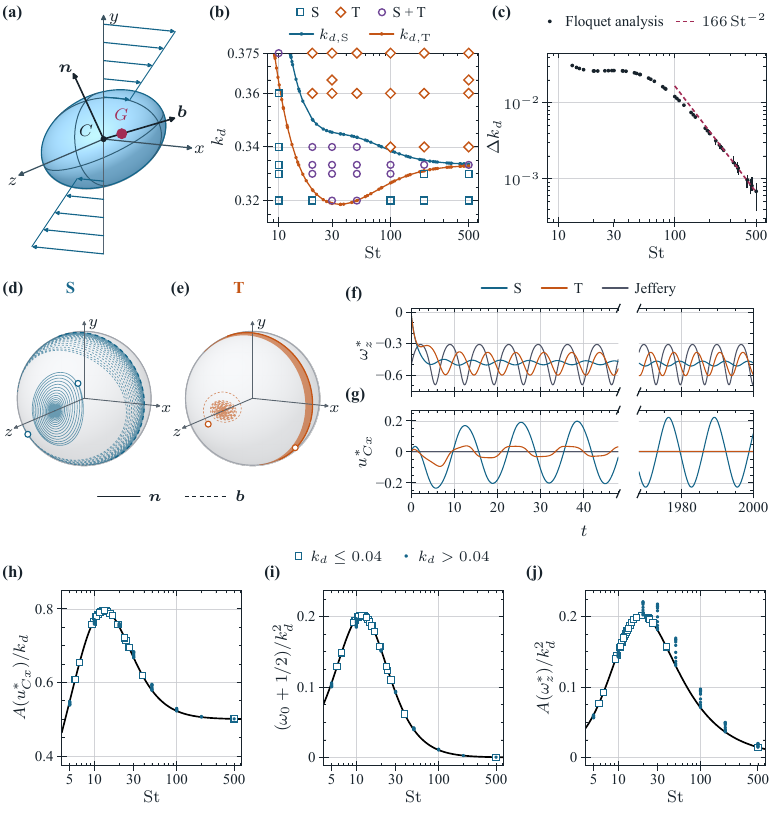}
\NextLinkTarget{obj-shear}
\caption{\textbf{Spinning and tumbling of an eccentric oblate spheroid in simple shear flow.} (a) Sketch of an eccentric oblate spheroid with the centroid $C$, mass centre $G$, orientation $\vct{n}$ and eccentricity direction $\vct{b}$. (b) Observed modes at 44 sampled cases in the phase diagram $(\mathrm{St},k_d)$ by FRA, where `S~+~T' denotes the bistable cases of spinning and tumbling modes. The coloured curves demonstrate the stability boundaries of the two modes. (c) Width of the bistable regime with respect to $\mathrm{St}$, with vertical segments showing the error bounds. The dashed line shows a fit over $200\leq\mathrm{St}\leq500$. (d,e) Trajectories of $\vct{n}$ (solid) and $\vct{b}$ (dashed) for two releases from rest at $\mathrm{St}=30$ and $k_d=0.33$, where the open circles mark the initial orientations and the visible orbits show the first 600 time units. (f,g) Angular velocity $\omega_z^{\ast}$ and streamwise velocity $u_{Cx}^{\ast}$ corresponding to panels (d,e), compared to the Jeffery orbit. (h--j) Normalised streamwise velocity amplitude, mean angular velocity deviation and its amplitude of the spinning cases, measured over eight periods. Black curves give the small-$k_d$ predictions in Eqs.~\eqref{eq:harmonic}--\eqref{eq:harmonic2}. In (j) the curve gives the leading second harmonic.}
\label{fig:shear}
\end{figure}

The simple shear flow is $\vct{u}_f=\kappa y\vct{e}_x$, where $\kappa$ is the shear rate. As shown in Fig.~\ref{fig:shear}(a), the external shape of the particle is an oblate spheroid with equatorial semi-axis $r_p$ and polar semi-axis $\lambda r_p$. In the particle frame $x'$-$y'$-$z'$, the orientation $\vct{n}$ and the eccentricity direction $\vct{b}$ are set along $z'$ and $x'$, respectively. By transferring a certain part of mass to the symmetrically opposite position, the mass centre $G$ is displaced from the centroid $C$, and the eccentric displacement is $\vct{r}_{CG}=k_d r_p \vct{b}$~\cite{Jiang2024}. We report the results at $\lambda=2/3$ for $0\leq k_d\leq3/8$ and $1\leq\mathrm{St}\leq500$, where $\mathrm{St}=\rho_p\kappa r_p^2/\mu$ is the Stokes number and $\rho_p$ is the mean particle density. We neglect gravity and the fluid inertia at small particle Reynolds numbers.

The dynamics for the eccentric particle are governed by
\begin{equation}
  m\dot{\vct{u}}_G=16\pi\mu r_p\tens{R}\tens{K}^{\prime}\tens{R}^{\mathsf{T}}(\vct{u}_f-\vct{u}_C),\\
 \label{eq:motion1}
\end{equation}
\begin{equation}
 \tens{I}^{\prime}_G\dot{\vct{\omega}}^{\prime}+\vct{\omega}^{\prime}\times(\tens{I}^{\prime}_G\vct{\omega}^{\prime})
 =\vct{M}^{\prime}_C-\vct{r}^{\prime}_{CG}\times16\pi\mu r_p\tens{K}^{\prime}\tens{R}^{\mathsf{T}}(\vct{u}_f-\vct{u}_C).
 \label{eq:motion2}
\end{equation}
Here, $\tens{K}^{\prime}$ is the dimensionless translational resistance matrix~\cite{BrennerCox1963}, and $\vct{M}^{\prime}_C$ is the Jeffery torque~\cite{Jeffery1922}. Primes denote values in the particle frame, and $\tens{R}$ is the rotation matrix from the particle frame to the laboratory frame. The fluid velocity $\vct{u}_f$ is measured at the particle centroid $C$, while the velocities of the particle centroid $C$ and the mass centre $G$ are connected by
\begin{equation}
   \vct{u}_C=\vct{u}_G+\vct{r}_{CG}\times\vct{\omega}.
\end{equation}
The inertia tensor about $G$ is
\begin{equation}
 \tens{I}^{\prime}_G={m r_p^2}\operatorname{diag}
 \left(\frac{1+\lambda^2}{5},\frac{1+\lambda^2-5k_d^2}{5},\frac{2-5k_d^2}{5}\right),
 \label{eq:inertia}
\end{equation}
where $m$ is the particle mass.

Hereafter, asterisks denote dimensionless values. Length, velocity and angular velocity are scaled by $r_p$, $\kappa r_p$ and $\kappa$, respectively, and $t$ is scaled by $\kappa^{-1}$.

\subsubsection{Long-term stable modes and regimes}
\label{sec331}

In the spinning mode (denoted by `S'), the particle orientation $\vct{n}$ aligns with the vorticity axis $z$, with the eccentric axis $\vct{b}$ rotating in the shear plane. In the tumbling mode (denoted by `T'), $\vct b$ aligns with the $z$-axis, with $\vct n$ rotating in the shear plane. FRA found that tumbling, which is unstable for a homogeneous oblate spheroid, can become stable as the eccentricity increases. In the bistable regime, changing the initial orientation can lead to either S or T. For example, at $\mathrm{St}=30$ and $k_d=0.33$, FRA found seven of twelve selected releases from rest approached S, while the other five approached T when varying only the initial orientation. In both cases, one axis spirals towards the $z$-axis while the other approaches the shear plane in the transient process (see Fig.~\ref{fig:shear}d,e).

First consider the tumbling mode. Once the initial slip has decayed, the velocities of $C$ and $G$ are equal, i.e., $\vct{u}_C^{\ast}=\vct{u}_G^{\ast}=y_C^{\ast}\vct{e}_x$, and the Stokes drag vanishes. The angle $\phi$ of $\vct{n}$ from the flow direction is controlled by~\cite{Cui2019}
\begin{equation}
 \frac{\mathrm{St}\,\lambda(\beta+\lambda^2\gamma)}{20}\ddot{\phi}+\dot{\phi}
 =\frac{1}{2}\left(\frac{\lambda^2-1}{\lambda^2+1}\cos 2\phi-1\right),
 \label{eq:angle}
\end{equation}
with the shape factors $\beta$ and $\gamma$ defined in Appendix~\ref{app3:floquet}. Since the moment of inertia about the $x^{\prime}$-axis is independent of the eccentricity $k_d$, the tumbling orbit is the same at any $k_d$. A slight tilt of $\vct{b}$ gives rise to a slip velocity and hence an additional torque $-\vct{r}_{CG}\times\delta\vct{F}$ about $G$, which can restore the alignment between $\vct{b}$ and the $z$-axis. Therefore, eccentricity can stabilise tumbling without changing the tumbling orbit itself, and this stabilization effect competes with the destabilizing effect of a homogeneous oblate tumbling as discussed below.

An oblate with large inertia behaves like a free rigid body undisturbed by the shear flow, whose stability depends on the hierarchy of the principal moments of inertia. Since the principal moment $I_{G,y^\prime y^\prime}$ about the $y^\prime$-axis is always the smallest, FRA obtained the critical eccentricity
\begin{equation}
  k_{d,0}=\sqrt{\frac{1-\lambda^2}{5}},
\end{equation}
at which $I_{G,x^\prime x^\prime}=I_{G,z^\prime z^\prime}$. With $\lambda=2/3$ in the present study, the critical eccentricity is $k_{d,0}=1/3$, and S is stable when $k_d<k_{d,0}$ since the intermediate moment of inertia is $I_{G,x^\prime x^\prime}$, while T is the opposite. This well describes the transition from S to T at high $\mathrm{St}$ in Fig.~\ref{fig:shear}(b).

At moderate $\mathrm{St}$, the bistable cases occur. The critical analysis above also helped FRA with the sampling of parameters in the numerical simulations here. For example, at $\mathrm{St}=100$, the first run of simulations yielded S-only at $k_d=0.32$, bistable at $k_d=0.33$ and $1/3$, and T-only at $k_d=0.34$. Guided by $k_{d,0}$ and the modes observed in the first run, FRA adaptively refined the sampling in its second run. At $\mathrm{St}=100$, it examined the intervals $[0.32,0.33]$ and $[1/3,0.34]$ for the onset of stability of T and the loss of stability of S, respectively, using the following methods.

To determine the bistable regime exactly, FRA calculated their periodic solutions by the shooting method and examined the growth of disturbances over one period by Floquet analysis~\cite{Cui2019,cui2025stability} (Appendix~\ref{app3:floquet}). This distinction between the stability of an orbit and the motion observed over a finite time is particularly important near the transition~\cite{Wang2026}. For example, with $k_d$ increasing at fixed $\mathrm{St}=30$, T becomes stable at $k_{d,\mathrm{T}}\simeq0.319$, whereas S remains stable until $k_{d,\mathrm{S}}\simeq0.345$. At the largest eccentricity $k_d=3/8$, the two corresponding transitions occur at $\mathrm{St}\simeq9.16$ and $12.7$. The two stability boundaries are demonstrated by coloured curves in Fig.~\ref{fig:shear}(b), with the bistable regime in between.

As shown in Fig.~\ref{fig:shear}(c), the width of the bistable regime $\Delta k_d=k_{d,\mathrm{S}}-k_{d,\mathrm{T}}$ varies little at moderate inertia $20\lesssim\mathrm{St}\lesssim35$, and then decreases to $O(10^{-4})$ at $\mathrm{St}=500$. A power law $\Delta k_d \propto \mathrm{St}^{-2}$ can be found, with $\Delta k_d\simeq166\,\mathrm{St}^{-2}$ obtained by a fit over $200\leq\mathrm{St}\leq500$. Inspired by the results of FRA, in Appendix~\ref{app3:width} we explain this power law and derive the rate at which the bistable regime narrows at large particle inertia.

The difference between the two modes is also evident in the translational motion (Fig.~\ref{fig:shear}g). At $\mathrm{St}=30$ and $k_d=0.33$, the streamwise velocity of the centroid diminishes in T but oscillates with an amplitude of 0.225 in S. Additionally, the full rotational period in Fig.~\ref{fig:shear}(f) is 12.83 for S and 12.89 for T, compared with $4\pi$ and $13\pi/3$ for a homogeneous inertialess particle spinning and tumbling, respectively. These results lead to the discussion in \S\ref{sec332} about the deviations of translational and angular velocities induced by eccentricity.

\subsubsection{Translational and angular velocities when spinning}
\label{sec332}

Here we consider the spinning mode. Writing $\vct{b}=(\cos\psi,\sin\psi,0)$, $\dot{\psi}=\omega_z^{\ast}$ and $\vct{s}=\vct{u}_C^{\ast}-y_C^{\ast}\vct{e}_x$, FRA obtained from Eqs.~\eqref{eq:motion1}--\eqref{eq:inertia} that
\begin{gather}
 \dot{\vct{s}}+\zeta\vct{s}+s_y\vct{e}_x=-k_d\ddot{\vct{b}},\label{eq:spin}\\
 \tau_r\left(1-\frac{5k_d^2}{2}\right)\dot{\omega}_z^{\ast}+\omega_z^{\ast}+\frac{1}{2}
 =B k_d(s_y\cos\psi-s_x\sin\psi),\label{eq:spinrate}
\end{gather}
where $\zeta=12/[\lambda\mathrm{St}(\chi+\alpha)]$, $B=3\alpha/(\chi+\alpha)$, and $\tau_r=\lambda\mathrm{St}\,\alpha/10$. At small eccentricity $k_d\ll1$,
\begin{equation}
  \ddot{\vct{b}}=-\frac{\vct{b}}{4}+O(k_d^2).
\end{equation}
To first order, the slip velocity oscillates at the frequency of spinning with zero mean. The drag torque has a steady part and a second harmonic, both of order $O(k_d^2)$. Considering the streamwise particle velocity amplitude, the period-averaged angular velocity $\omega_0=\langle\omega_z^{\ast}\rangle_P$ and its second-harmonic amplitude, FRA obtained
\begin{gather}
 A(u_{Cx}^{\ast})\simeq\frac{k_d\sqrt{1+36\zeta^2}}{2(1+4\zeta^2)},\label{eq:harmonic}\\
 \omega_0+\frac{1}{2}\simeq\frac{4Bk_d^2\zeta^2}{(1+4\zeta^2)^2},\label{eq:meanspin}\\
 A_2(\omega_z^{\ast})\simeq\frac{Bk_d^2}{2(1+4\zeta^2)\sqrt{1+\tau_r^2}}.\label{eq:harmonic2}
\end{gather}
Eccentricity slows the mean rotation. Meanwhile, FRA discovered the scaling law with $k_d$ in Eq.~\eqref{eq:harmonic} and with $k_d^2$ in Eqs.~\eqref{eq:meanspin}--\eqref{eq:harmonic2}, as plotted in Fig.~\ref{fig:shear}(h--j).

Furthermore, the deviation of mean angular velocity from a matched homogeneous oblate and the amplitudes of translational and angular velocity attain their peaks at, respectively,
\begin{gather}
 \mathrm{St}_0=\frac{24}{\lambda(\chi+\alpha)},\label{eq:peak}\\
 \mathrm{St}_u=\frac{3}{\sqrt{7}}\,\mathrm{St}_0,\label{eq:peaku}\\
 \mathrm{St}_\omega=\mathrm{St}_0\sqrt{\frac{1+\sqrt{1+25/(2B^2)}}{2}}.\label{eq:peakomega}
\end{gather}
At $\lambda=2/3$, the square symbols in Fig.~\ref{fig:shear}(h--j) obtained from the simulations at $k_d\le0.04$ coincide well with the solid curves plotted by Eqs.~\eqref{eq:harmonic}--\eqref{eq:harmonic2}, and FRA predicted the corresponding maxima at $\mathrm{St}=11.7$, 13.2 and 19.3 by Eqs.~\eqref{eq:peak}--\eqref{eq:peakomega}. Beyond small $k_d$, for example at $\mathrm{St}=30$ with a large eccentricity $k_d=0.33$, Eq.~\eqref{eq:harmonic2} underestimates $A_2(\omega_z^{\ast})$ by $15.6\%$, whereas the predictions of streamwise velocity amplitude and mean angular velocity deviation differ from their simulation results by only about $2\%$.

Completed within two days including computation time (Fig.~\ref{fig:timelines}c), FRA successfully determined the two long-term stable modes with three regimes including the bistable one, and quantitatively predicted the effect of eccentricity on the translational and angular dynamics, where we supplied only the initial research question and one extra round of guidance from our perspective (see Appendix~\ref{app:research3}). This case proves the capability of FRA to discover new knowledge in fluid mechanics autonomously with little intervention and assistance by human specialists.

\section{Conclusions and outlook}\label{sec:conclusions}

In the present paper, we introduce Fluid Research Agent (FRA), a multi-agent system that designs its own research workflows and supports closed-loop deepening for autonomous scientific discovery in fluid mechanics. FRA involves 10 collaborative agentic roles with specialised domain skills, expanding across three research layers, including analytical derivations, numerical experiments, and other scientific requirements. To achieve case-dependent orchestration and closed-loop progression, the central Coordinator agent designs dynamic workflows according to current research outcomes and can autonomously pursue deeper insights within and beyond current research scopes. Additional features in runtime controls, including configurable model/context assignment and automatic wait/wakeup for computations, ensure the performance of FRA in long-term tasks.

Across three studies in particle dynamics, we demonstrate how AI agents can contribute to the critical examination of existing knowledge, the development of new theoretical descriptions, and the discovery of physical mechanisms. In case 1 concerning the electrophoretic mobility of nearly spherical particles, FRA independently reproduced the first-order dependence of the axial mobility on the shape quadrupole, and found that the coefficient $\sigma_2$ remains positive at arbitrary Debye length with a maximum at $\kappa a\simeq2.31$. The theoretically predicted shape-dependent corrections of mobilities were verified by independently solving the field equations for spheroids. By comparing FRA's outcomes with the published paper, we attribute the sign reversal reported in Ref.~\cite{Ganguly2026} to the erroneous sign of $\widetilde A$. The mobility tensor derived by FRA without truncating the shape expansion is new knowledge, which indicates that a non-axisymmetric shape perturbation can induce transverse migration without changing the axial mobility to first order.

In case 2 concerning spheroids tumbling in Gaussian random flows, FRA adapted the supplied Eulerian--Lagrangian solver and tracked the particles for $8\tau$. Considering the finite observation time, FRA therefore derived a finite-time expression for the mean-square tumbling rate to second and fourth order in $\mathrm{Ku}$, and the second-order coefficient recovers the formulation in Ref.~\cite{Gustavsson2014} in the long-time limit. At large $\mathrm{St}$, the second-order finite-time tumbling rate decreases as $\mathrm{St}^{-2}$ at a fixed development time and as $\mathrm{St}^{-1}$ in the steady state. At $\mathrm{Ku}=0.1$, including the fourth-order correction reduced the relative error for all simulated particle configurations. The capability of FRA to adapt and run numerical solvers, which is indispensable for scientific research in fluid mechanics, is demonstrated in this study.

In case 3, the open question, FRA investigated whether an eccentric oblate could exhibit both stable spinning and stable tumbling in shear flow and how eccentricity affected its dynamics. FRA found a bistable regime where varying the initial orientation could select either spinning or tumbling. Using the hierarchy of the principal moments of inertia, FRA derived an expression for the critical eccentricity $k_{d,0}=\sqrt{(1-\lambda^2)/5}$, which guided its refinement of sampling in numerical simulations. The two stability boundaries in the phase diagram were obtained by Floquet analysis. For spinning at small eccentricity, the streamwise velocity amplitude is proportional to $k_d$, whereas the mean angular velocity deviation and the second-harmonic amplitude of the angular velocity are both of order $k_d^2$. FRA predicted the Stokes numbers at which these quantities attain their maxima. Taken together, the three independent studies demonstrate that AI can autonomously conduct scientific research and discover new knowledge in fluid mechanics within the architecture of FRA.

Despite the advantages and capabilities of FRA discussed above, limitations at the present stage are also noted. Most importantly, FRA makes limited use of the memory and experience gained in its previous studies. For example, a natural extension of case 3 would be testing the sensitivity of the dynamics of eccentric spheroids to their initial orientations in weakly fluctuating shear flows, where FRA could probably combine the decay rates of disturbances in steady shear with the correlation timescale of fluctuations in its further investigation. Meanwhile, the ability to perform expert-like reasoning is still challenging for agents. Promisingly, a future version of FRA with a progressive and reusable knowledge base would be a first step towards recursive self-improvement (RSI) in autonomous knowledge discovery in fluid mechanics.

\backmatter
\bibliography{sn-bibliography}

\begin{thebibliography}{10}
\providecommand{\bibinfo}[2]{#2}
\bibcommenthead

\bibitem{Wei2022ChainOfThought}
\bibinfo{author}{Wei, J.} \emph{et~al.}
\newblock \bibinfo{title}{Chain-of-thought prompting elicits reasoning in large language models}.
\newblock In \emph{\bibinfo{booktitle}{Advances in Neural Information Processing Systems}}, Vol.~\bibinfo{volume}{35}, \mbox{\bibinfo{pages}{24824--24837}}~(\bibinfo{year}{2022}).

\bibitem{OpenAI2023GPT4}
\bibinfo{author}{{OpenAI}}.
\newblock \bibinfo{title}{{GPT-4} technical report}.
\newblock \bibinfo{eprint}{arXiv:2303.08774}~(\bibinfo{year}{2023}).

\bibitem{Guo2025DeepSeekR1}
\bibinfo{author}{Guo, D.} \emph{et~al.}
\newblock \bibinfo{title}{{DeepSeek-R1} incentivizes reasoning in {LLMs} through reinforcement learning}.
\newblock \emph{\bibinfo{journal}{Nature}} \textbf{\bibinfo{volume}{645}}, \mbox{\bibinfo{pages}{633--638}}~(\bibinfo{year}{2025}).

\bibitem{Pinheiro2026Olympiad}
\bibinfo{author}{{Carrit Delgado Pinheiro}, L.} \emph{et~al.}
\newblock \bibinfo{title}{Gold-medal performance by {LLMs} at the {International Olympiad on Astronomy and Astrophysics}}.
\newblock \emph{\bibinfo{journal}{Nature Astronomy}} \textbf{\bibinfo{volume}{10}}, \mbox{\bibinfo{pages}{1885--1893}}~(\bibinfo{year}{2026}).

\bibitem{Wu2024AutoGen}
\bibinfo{author}{Wu, Q.} \emph{et~al.}
\newblock \bibinfo{title}{{AutoGen}: Enabling next-gen {LLM} applications via multi-agent conversations}.
\newblock In \emph{\bibinfo{booktitle}{First Annual Conference on Language Modeling ({COLM})}}, \mbox{\bibinfo{pages}{6490--6535}}~(\bibinfo{year}{2024}).

\bibitem{Hong2024MetaGPT}
\bibinfo{author}{Hong, S.} \emph{et~al.}
\newblock \bibinfo{title}{{MetaGPT}: Meta programming for a multi-agent collaborative framework}.
\newblock In \emph{\bibinfo{booktitle}{International Conference on Learning Representations}}~(\bibinfo{year}{2024}).

\bibitem{King2009AutomationScience}
\bibinfo{author}{King, R.~D.} \emph{et~al.}
\newblock \bibinfo{title}{The automation of science}.
\newblock \emph{\bibinfo{journal}{Science}} \textbf{\bibinfo{volume}{324}}, \mbox{\bibinfo{pages}{85--89}}~(\bibinfo{year}{2009}).

\bibitem{Grizou2020CuriousRobot}
\bibinfo{author}{Grizou, J.}, \bibinfo{author}{Points, L.~J.}, \bibinfo{author}{Sharma, A.} \& \bibinfo{author}{Cronin, L.}
\newblock \bibinfo{title}{A curious formulation robot enables the discovery of a novel protocell behavior}.
\newblock \emph{\bibinfo{journal}{Science Advances}} \textbf{\bibinfo{volume}{6}}, \mbox{\bibinfo{pages}{eaay4237}}~(\bibinfo{year}{2020}).

\bibitem{Boiko2023Coscientist}
\bibinfo{author}{Boiko, D.~A.}, \bibinfo{author}{MacKnight, R.}, \bibinfo{author}{Kline, B.} \& \bibinfo{author}{Gomes, G.}
\newblock \bibinfo{title}{Autonomous chemical research with large language models}.
\newblock \emph{\bibinfo{journal}{Nature}} \textbf{\bibinfo{volume}{624}}, \mbox{\bibinfo{pages}{570--578}}~(\bibinfo{year}{2023}).

\bibitem{Lu2024AIScientist}
\bibinfo{author}{Lu, C.} \emph{et~al.}
\newblock \bibinfo{title}{The {AI Scientist}: Towards fully automated open-ended scientific discovery}.
\newblock \bibinfo{eprint}{arXiv:2408.06292}~(\bibinfo{year}{2024}).

\bibitem{Yamada2025AIScientist2}
\bibinfo{author}{Yamada, Y.} \emph{et~al.}
\newblock \bibinfo{title}{The {AI Scientist-v2}: Workshop-level automated scientific discovery via agentic tree search}.
\newblock \bibinfo{eprint}{arXiv:2504.08066}~(\bibinfo{year}{2025}).

\bibitem{Lu2026AIScientist}
\bibinfo{author}{Lu, C.} \emph{et~al.}
\newblock \bibinfo{title}{Towards end-to-end automation of {AI} research}.
\newblock \emph{\bibinfo{journal}{Nature}} \textbf{\bibinfo{volume}{651}}, \mbox{\bibinfo{pages}{914--919}}~(\bibinfo{year}{2026}).

\bibitem{Schmidgall2025AgentLab}
\bibinfo{author}{Schmidgall, S.} \emph{et~al.}
\newblock \bibinfo{title}{{Agent Laboratory}: Using {LLM} agents as research assistants}.
\newblock In \emph{\bibinfo{booktitle}{Findings of the Association for Computational Linguistics: {EMNLP} 2025}}, \mbox{\bibinfo{pages}{5977--6043}}~(\bibinfo{publisher}{Association for Computational Linguistics}, \bibinfo{address}{Suzhou, China}, \bibinfo{year}{2025}).

\bibitem{Schmidgall2025AgentRxiv}
\bibinfo{author}{Schmidgall, S.} \& \bibinfo{author}{Moor, M.}
\newblock \bibinfo{title}{{AgentRxiv}: Towards collaborative autonomous research}.
\newblock \bibinfo{eprint}{arXiv:2503.18102}~(\bibinfo{year}{2025}).

\bibitem{Ghafarollahi2025SciAgents}
\bibinfo{author}{Ghafarollahi, A.} \& \bibinfo{author}{Buehler, M.~J.}
\newblock \bibinfo{title}{{SciAgents}: Automating scientific discovery through bioinspired multi-agent intelligent graph reasoning}.
\newblock \emph{\bibinfo{journal}{Advanced Materials}} \textbf{\bibinfo{volume}{37}}, \mbox{\bibinfo{pages}{2413523}}~(\bibinfo{year}{2025}).

\bibitem{Swanson2025VirtualLab}
\bibinfo{author}{Swanson, K.}, \bibinfo{author}{Wu, W.}, \bibinfo{author}{Bulaong, N.~L.}, \bibinfo{author}{Pak, J.~E.} \& \bibinfo{author}{Zou, J.}
\newblock \bibinfo{title}{The {Virtual Lab} of {AI} agents designs new {SARS-CoV-2} nanobodies}.
\newblock \emph{\bibinfo{journal}{Nature}} \textbf{\bibinfo{volume}{646}}, \mbox{\bibinfo{pages}{716--723}}~(\bibinfo{year}{2025}).

\bibitem{Gottweis2026CoScientist}
\bibinfo{author}{Gottweis, J.} \emph{et~al.}
\newblock \bibinfo{title}{Accelerating scientific discovery with {Co-Scientist}}.
\newblock \emph{\bibinfo{journal}{Nature}} \textbf{\bibinfo{volume}{655}}, \mbox{\bibinfo{pages}{487--496}}~(\bibinfo{year}{2026}).

\bibitem{Ghareeb2026Robin}
\bibinfo{author}{Ghareeb, A.~E.} \emph{et~al.}
\newblock \bibinfo{title}{A multi-agent system for automating scientific discovery}.
\newblock \emph{\bibinfo{journal}{Nature}} \textbf{\bibinfo{volume}{655}}, \mbox{\bibinfo{pages}{497--505}}~(\bibinfo{year}{2026}).

\bibitem{Mitchener2025Kosmos}
\bibinfo{author}{Mitchener, L.} \emph{et~al.}
\newblock \bibinfo{title}{{Kosmos}: An {AI} scientist for autonomous discovery}.
\newblock \bibinfo{eprint}{arXiv:2511.02824}~(\bibinfo{year}{2025}).

\bibitem{Lyu2026EvoScientist}
\bibinfo{author}{Lyu, Y.} \emph{et~al.}
\newblock \bibinfo{title}{{EvoScientist}: Towards multi-agent evolving {AI} scientists for end-to-end scientific discovery}.
\newblock \bibinfo{eprint}{arXiv:2603.08127}~(\bibinfo{year}{2026}).

\bibitem{Li2024MultiAgentSurvey}
\bibinfo{author}{Li, X.}, \bibinfo{author}{Wang, S.}, \bibinfo{author}{Zeng, S.}, \bibinfo{author}{Wu, Y.} \& \bibinfo{author}{Yang, Y.}
\newblock \bibinfo{title}{A survey on {LLM}-based multi-agent systems: workflow, infrastructure, and challenges}.
\newblock \emph{\bibinfo{journal}{Vicinagearth}} \textbf{\bibinfo{volume}{1}}, \mbox{\bibinfo{pages}{9}}~(\bibinfo{year}{2024}).

\bibitem{Lee2026AgenticCFD}
\bibinfo{author}{Lee, K.} \& \bibinfo{author}{Kim, I.}
\newblock \bibinfo{title}{Agentic {AI} for computational fluid dynamics: A review}.
\newblock \emph{\bibinfo{journal}{Applied Mechanics}} \textbf{\bibinfo{volume}{7}}, \mbox{\bibinfo{pages}{81}}~(\bibinfo{year}{2026}).

\bibitem{Du2024LLM4ED}
\bibinfo{author}{Du, M.}, \bibinfo{author}{Chen, Y.}, \bibinfo{author}{Wang, Z.}, \bibinfo{author}{Nie, L.} \& \bibinfo{author}{Zhang, D.}
\newblock \bibinfo{title}{Large language models for automatic equation discovery of nonlinear dynamics}.
\newblock \emph{\bibinfo{journal}{Physics of Fluids}} \textbf{\bibinfo{volume}{36}}, \mbox{\bibinfo{pages}{097121}}~(\bibinfo{year}{2024}).

\bibitem{Xu2025Microrobots}
\bibinfo{author}{Xu, Z.} \& \bibinfo{author}{Zhu, L.}
\newblock \bibinfo{title}{Training microrobots to swim by a large language model}.
\newblock \emph{\bibinfo{journal}{Physical Review Applied}} \textbf{\bibinfo{volume}{23}}, \mbox{\bibinfo{pages}{044058}}~(\bibinfo{year}{2025}).

\bibitem{Ganguly2026}
\bibinfo{author}{Ganguly, A.} \& \bibinfo{author}{Gupta, A.}
\newblock \bibinfo{title}{Shape-dependence of electrophoretic mobility: an {AI}-assisted perturbation analysis}.
\newblock \emph{\bibinfo{journal}{Journal of Fluid Mechanics}} \textbf{\bibinfo{volume}{1041}}, \mbox{\bibinfo{pages}{A14}}~(\bibinfo{year}{2026}).

\bibitem{Zhang2025ShapeOpt}
\bibinfo{author}{Zhang, X.} \emph{et~al.}
\newblock \bibinfo{title}{Using large language models for parametric shape optimization}.
\newblock \emph{\bibinfo{journal}{Physics of Fluids}} \textbf{\bibinfo{volume}{37}}, \mbox{\bibinfo{pages}{083601}}~(\bibinfo{year}{2025}).

\bibitem{Yang2025Turbulence}
\bibinfo{author}{Yang, Z.}, \bibinfo{author}{Bin, Y.}, \bibinfo{author}{Shi, Y.} \& \bibinfo{author}{Yang, X. I.~A.}
\newblock \bibinfo{title}{Large language model driven development of turbulence models}.
\newblock \emph{\bibinfo{journal}{Flow}} \textbf{\bibinfo{volume}{5}}, \mbox{\bibinfo{pages}{E40}}~(\bibinfo{year}{2025}).

\bibitem{Chen2024MetaOpenFOAM}
\bibinfo{author}{Chen, Y.}, \bibinfo{author}{Zhu, X.}, \bibinfo{author}{Zhou, H.} \& \bibinfo{author}{Ren, Z.}
\newblock \bibinfo{title}{{MetaOpenFOAM}: an {LLM}-based multi-agent framework for {CFD}}.
\newblock \bibinfo{eprint}{arXiv:2407.21320}~(\bibinfo{year}{2024}).

\bibitem{Yue2025FoamAgent}
\bibinfo{author}{Yue, L.} \emph{et~al.}
\newblock \bibinfo{title}{{Foam-Agent}: A large language model-based multi-agent framework for automating computational fluid dynamics workflows}.
\newblock \emph{\bibinfo{journal}{Computer Methods in Applied Mechanics and Engineering}} \textbf{\bibinfo{volume}{461}}, \mbox{\bibinfo{pages}{119271}}~(\bibinfo{year}{2026}).

\bibitem{Fan2026ChatCFD}
\bibinfo{author}{Fan, E.} \emph{et~al.}
\newblock \bibinfo{title}{{ChatCFD}: A large language model-driven agent for end-to-end computational fluid dynamics automation with structured knowledge and reasoning}.
\newblock \emph{\bibinfo{journal}{Advanced Intelligent Discovery}} \textbf{\bibinfo{volume}{2}}, \mbox{\bibinfo{pages}{e202500174}}~(\bibinfo{year}{2026}).

\bibitem{Feng2026OpenFOAMGPT2}
\bibinfo{author}{Feng, J.}, \bibinfo{author}{Xu, R.} \& \bibinfo{author}{Chu, X.}
\newblock \bibinfo{title}{{OpenFOAMGPT} 2.0: end-to-end, trustworthy automation for computational fluid dynamics}.
\newblock \emph{\bibinfo{journal}{International Journal of Heat and Fluid Flow}} \textbf{\bibinfo{volume}{120}}, \mbox{\bibinfo{pages}{110399}}~(\bibinfo{year}{2026}).

\bibitem{Sha2026FMAgent}
\bibinfo{author}{Sha, H.} \emph{et~al.}
\newblock \bibinfo{title}{{FMAgent}: Autonomous multi-agent system for fluid mechanics}.
\newblock \emph{\bibinfo{journal}{Advanced Engineering Informatics}} \textbf{\bibinfo{volume}{76}}, \mbox{\bibinfo{pages}{104988}}~(\bibinfo{year}{2026}).

\bibitem{Nguyen2025DMFAgents}
\bibinfo{author}{Nguyen, D.-N.}, \bibinfo{author}{Tong, R. K.-Y.} \& \bibinfo{author}{Dinh, N.-D.}
\newblock \bibinfo{title}{{DropMicroFluidAgents} ({DMFAs}): Autonomous droplet microfluidic research framework through large language model agents}.
\newblock \emph{\bibinfo{journal}{Digital Discovery}} \textbf{\bibinfo{volume}{4}}, \mbox{\bibinfo{pages}{2827--2851}}~(\bibinfo{year}{2025}).

\bibitem{Vishwasrao2026PDE}
\bibinfo{author}{Vishwasrao, A.} \emph{et~al.}
\newblock \bibinfo{title}{Agentic exploration of {PDE} spaces using latent foundation models for parameterized simulations}.
\newblock \bibinfo{eprint}{arXiv:2604.09584}~(\bibinfo{year}{2026}).

\bibitem{Liu2026Gradient}
\bibinfo{author}{Liu, Y.}, \bibinfo{author}{Fan, X.}, \bibinfo{author}{Xu, M.} \& \bibinfo{author}{Wang, J.-X.}
\newblock \bibinfo{title}{Gradient-aware {AI} agents for autonomous turbulence model discovery via differentiable {CFD}}.
\newblock \bibinfo{eprint}{arXiv:2611.16082}~(\bibinfo{year}{2026}).

\bibitem{Feng2025AIFluidScientist}
\bibinfo{author}{Feng, H.}, \bibinfo{author}{Ye, L.} \& \bibinfo{author}{Fan, D.}
\newblock \bibinfo{title}{Towards an {AI Fluid Scientist}: {LLM}-powered scientific discovery in experimental fluid mechanics}.
\newblock \bibinfo{eprint}{arXiv:2512.04716}~(\bibinfo{year}{2025}).

\bibitem{Somasekharan2026AICFD}
\bibinfo{author}{Somasekharan, N.} \emph{et~al.}
\newblock \bibinfo{title}{{AI CFD Scientist}: Toward open-ended computational fluid dynamics discovery with physics-aware {AI} agents}.
\newblock \bibinfo{eprint}{arXiv:2605.06607}~(\bibinfo{year}{2026}).

\bibitem{Chen2026DEScover}
\bibinfo{author}{Chen, J.}, \bibinfo{author}{Yang, X. I.~A.} \& \bibinfo{author}{He, P.}
\newblock \bibinfo{title}{Automated discovery of physically interpretable subgrid length scales for detached eddy simulation via agentic {AI}}.
\newblock \bibinfo{eprint}{arXiv:2610.29850}~(\bibinfo{year}{2026}).

\bibitem{Feng2026TurbulenceAI}
\bibinfo{author}{Feng, J.}, \bibinfo{author}{Qi, Y.}, \bibinfo{author}{Xu, R.}, \bibinfo{author}{Pandey, S.} \& \bibinfo{author}{Chu, X.}
\newblock \bibinfo{title}{{Turbulence.ai}: an end-to-end {AI} scientist for fluid mechanics}.
\newblock \emph{\bibinfo{journal}{Theoretical and Applied Mechanics Letters}} \textbf{\bibinfo{volume}{16}}, \mbox{\bibinfo{pages}{100620}}~(\bibinfo{year}{2026}).

\bibitem{Gustavsson2014}
\bibinfo{author}{Gustavsson, K.}, \bibinfo{author}{Einarsson, J.} \& \bibinfo{author}{Mehlig, B.}
\newblock \bibinfo{title}{Tumbling of small axisymmetric particles in random and turbulent flows}.
\newblock \emph{\bibinfo{journal}{Physical Review Letters}} \textbf{\bibinfo{volume}{112}}, \mbox{\bibinfo{pages}{014501}}~(\bibinfo{year}{2014}).

\bibitem{Henry1931}
\bibinfo{author}{Henry, D.~C.}
\newblock \bibinfo{title}{The cataphoresis of suspended particles. {Part I. The} equation of cataphoresis}.
\newblock \emph{\bibinfo{journal}{Proceedings of the Royal Society of London. Series A}} \textbf{\bibinfo{volume}{133}}, \mbox{\bibinfo{pages}{106--129}}~(\bibinfo{year}{1931}).

\bibitem{YoonKim1989}
\bibinfo{author}{Yoon, B.~J.} \& \bibinfo{author}{Kim, S.}
\newblock \bibinfo{title}{Electrophoresis of spheroidal particles}.
\newblock \emph{\bibinfo{journal}{Journal of Colloid and Interface Science}} \textbf{\bibinfo{volume}{128}}, \mbox{\bibinfo{pages}{275--288}}~(\bibinfo{year}{1989}).

\bibitem{KimYoon2002}
\bibinfo{author}{Kim, J.~Y.} \& \bibinfo{author}{Yoon, B.~J.}
\newblock \bibinfo{title}{Electrophoretic motion of a slightly deformed sphere with a nonuniform zeta potential distribution}.
\newblock \emph{\bibinfo{journal}{Journal of Colloid and Interface Science}} \textbf{\bibinfo{volume}{251}}, \mbox{\bibinfo{pages}{318--330}}~(\bibinfo{year}{2002}).

\bibitem{GustavssonMehlig2016}
\bibinfo{author}{Gustavsson, K.} \& \bibinfo{author}{Mehlig, B.}
\newblock \bibinfo{title}{Statistical models for spatial patterns of heavy particles in turbulence}.
\newblock \emph{\bibinfo{journal}{Advances in Physics}} \textbf{\bibinfo{volume}{65}}, \mbox{\bibinfo{pages}{1--57}}~(\bibinfo{year}{2016}).

\bibitem{Lundell2010}
\bibinfo{author}{Lundell, F.} \& \bibinfo{author}{Carlsson, A.}
\newblock \bibinfo{title}{Heavy ellipsoids in creeping shear flow: Transitions of the particle rotation rate and orbit shape}.
\newblock \emph{\bibinfo{journal}{Physical Review E}} \textbf{\bibinfo{volume}{81}}, \mbox{\bibinfo{pages}{016323}}~(\bibinfo{year}{2010}).

\bibitem{Einarsson2014}
\bibinfo{author}{Einarsson, J.}, \bibinfo{author}{Angilella, J.~R.} \& \bibinfo{author}{Mehlig, B.}
\newblock \bibinfo{title}{Orientational dynamics of weakly inertial axisymmetric particles in steady viscous flows}.
\newblock \emph{\bibinfo{journal}{Physica D: Nonlinear Phenomena}} \textbf{\bibinfo{volume}{278--279}}, \mbox{\bibinfo{pages}{79--85}}~(\bibinfo{year}{2014}).

\bibitem{Challabotla2015}
\bibinfo{author}{Challabotla, N.~R.}, \bibinfo{author}{Nilsen, C.} \& \bibinfo{author}{Andersson, H.~I.}
\newblock \bibinfo{title}{On rotational dynamics of inertial disks in creeping shear flow}.
\newblock \emph{\bibinfo{journal}{Physics Letters A}} \textbf{\bibinfo{volume}{379}}, \mbox{\bibinfo{pages}{157--162}}~(\bibinfo{year}{2015}).

\bibitem{Cui2019}
\bibinfo{author}{Cui, Z.}, \bibinfo{author}{Zhao, L.}, \bibinfo{author}{Huang, W.-X.} \& \bibinfo{author}{Xu, C.-X.}
\newblock \bibinfo{title}{Stability analysis of rotational dynamics of ellipsoids in simple shear flow}.
\newblock \emph{\bibinfo{journal}{Physics of Fluids}} \textbf{\bibinfo{volume}{31}}, \mbox{\bibinfo{pages}{023301}}~(\bibinfo{year}{2019}).

\bibitem{Jiang2024}
\bibinfo{author}{Jiang, X.}, \bibinfo{author}{Xu, C.} \& \bibinfo{author}{Zhao, L.}
\newblock \bibinfo{title}{Settling and collision of spheroidal particles with an offset mass centre in a quiescent fluid}.
\newblock \emph{\bibinfo{journal}{Journal of Fluid Mechanics}} \textbf{\bibinfo{volume}{984}}, \mbox{\bibinfo{pages}{A40}}~(\bibinfo{year}{2024}).

\bibitem{BrennerCox1963}
\bibinfo{author}{Brenner, H.} \& \bibinfo{author}{Cox, R.~G.}
\newblock \bibinfo{title}{The resistance to a particle of arbitrary shape in translational motion at small {Reynolds} numbers}.
\newblock \emph{\bibinfo{journal}{Journal of Fluid Mechanics}} \textbf{\bibinfo{volume}{17}}, \mbox{\bibinfo{pages}{561--595}}~(\bibinfo{year}{1963}).

\bibitem{Jeffery1922}
\bibinfo{author}{Jeffery, G.~B.}
\newblock \bibinfo{title}{The motion of ellipsoidal particles immersed in a viscous fluid}.
\newblock \emph{\bibinfo{journal}{Proceedings of the Royal Society of London. Series A}} \textbf{\bibinfo{volume}{102}}, \mbox{\bibinfo{pages}{161--179}}~(\bibinfo{year}{1922}).

\bibitem{cui2025stability}
\bibinfo{author}{Cui, Z.}, \bibinfo{author}{Jiang, X.}, \bibinfo{author}{Qiu, J.} \& \bibinfo{author}{Zhao, L.}
\newblock \bibinfo{title}{Stability analysis on the angular dynamics of a spheroid in simple shear flow: influence of slip-induced fluid-inertial torque}.
\newblock \emph{\bibinfo{journal}{Journal of Fluid Mechanics}} \textbf{\bibinfo{volume}{1021}}, \mbox{\bibinfo{pages}{A1}}~(\bibinfo{year}{2025}).

\bibitem{Wang2026}
\bibinfo{author}{Wang, Z.} \emph{et~al.}
\newblock \bibinfo{title}{Inertial rotation of a small oblate spheroid in a simple shear flow}.
\newblock \emph{\bibinfo{journal}{Journal of Fluid Mechanics}} \textbf{\bibinfo{volume}{1048}}, \mbox{\bibinfo{pages}{A59}}~(\bibinfo{year}{2026}).

\bibitem{Ganguly2024}
\bibinfo{author}{Ganguly, A.}, \bibinfo{author}{Roychowdhury, S.} \& \bibinfo{author}{Gupta, A.}
\newblock \bibinfo{title}{Unified mobility expressions for externally driven and self-phoretic propulsion of particles}.
\newblock \emph{\bibinfo{journal}{Journal of Fluid Mechanics}} \textbf{\bibinfo{volume}{994}}, \mbox{\bibinfo{pages}{A2}}~(\bibinfo{year}{2024}).

\end{thebibliography}

\clearpage
\begin{appendices}
\section{Expression of \texorpdfstring{$\sigma_2(\kappa a)$}{sigma2(kappa a)} in case 1} \label{app1}
\begingroup
\renewcommand{\theHequation}{appendix.A.\arabic{equation}}

To obtain the concrete expression of $\sigma_2(\kappa a)$, FRA applied the reciprocal theorem~\cite{Ganguly2024} with linear screening and negligible ion advection and surface conduction, obtaining
\begin{equation}
 \sigma_2(\kappa a)=\alpha_2^{\mathrm{drag}}+\frac{\mathcal{J}^{\prime}(0)}{\mathcal{J}(0)},
 \label{eq:reciprocal}
\end{equation}
\begin{equation}
 \mathcal{J}(\varepsilon)=\int_{V_f}\frac{\psi}{\zeta}
 \frac{\nabla\Phi}{E_\infty}\cdot
 \left(\frac{\hat{\vct{u}}}{\hat{U}}-\vct{e}_z\right)\,\mathrm{d}V.
 \label{eq:reciprocal2}
\end{equation}
Here $\alpha_2^{\mathrm{drag}}=1/5$ and the prime denotes differentiation with respect to $\varepsilon$. The equilibrium and applied potentials $\psi$ and $\Phi$ couple to the auxiliary Stokes flow $\hat{\vct{u}}$. For $f=P_2(\cos\theta)$ and $\vct{p}=\vct{e}_z$, FRA expanded the fields about $r=a$ and used Legendre orthogonality. With $s=r/a$ and $k_2$ the modified spherical Bessel function of the second kind, we obtain
\begin{equation}
\begin{aligned}
 \sigma_2(\kappa a)=\frac{1}{5}+\frac{(\kappa a)^2}{15f_H(\kappa a)}
 \int_1^\infty \Bigg[&
 \mathrm{e}^{-\kappa a(s-1)}
 \left(2-\frac{2}{s^3}+\frac{3}{s^5}\right)\\
 &{}+\frac{4(1+\kappa a)s^2}{3}\frac{k_2(\kappa a s)}{k_2(\kappa a)}
 \big(\widetilde{A}(s)-\widetilde{B}(s)\big)\Bigg]\,\mathrm{d}s,
\end{aligned} \label{eq:sigma2radial}
\end{equation}
where
\begin{equation}
 \widetilde{A}(s)=\left(1-\frac{1}{s^3}\right)\left(1-\frac{3}{2s}+\frac{1}{2s^3}\right),
\end{equation}
\begin{equation}
 \widetilde{B}(s)=\left(1+\frac{1}{2s^3}\right)\left(1-\frac{3}{4s}-\frac{1}{4s^3}\right),
\end{equation}
\begin{equation}
 f_H(\kappa a)=1+\int_1^\infty\mathrm{e}^{-\kappa a(s-1)}\left(\frac{2}{s^5}-\frac{5}{s^7}\right)\,\mathrm{d}s.
\end{equation}

\endgroup

\section{Fourth-order correction in case 2}\label{app2}
\begingroup
\setcounter{equation}{0}
\renewcommand{\theHequation}{appendix.B.\arabic{equation}}

Equation~\eqref{eq:quartic} requires the first three coefficients of $\vct{p}=\dot{\vct{n}}$ in powers of $\mathrm{Ku}$. We first fix the release position $\vct{x}_0$ and orientation $\vct{n}_0$. Dots denote derivatives with respect to $t/\tau$. For the velocity gradient $\tens{A}=\nabla\vct{u}$, with $A_{ij}=\partial_j u_i$, the Jeffery forcing on particle orientation is
\begin{equation}
 \vct{f}(\vct{n},\tens{A})=\vct{\Omega}\times\vct{n}
 +\Lambda\big[\tens{S}\vct{n}-(\vct{n}\cdot\tens{S}\vct{n})\vct{n}\big].
 \label{eq:q4f}
\end{equation}
For $\mathrm{St}>0$, let $\tens{D}(\vct{n})$ denote the tensor in square brackets in Eq.~\eqref{eq:case2_gov3} divided by $\mathrm{St}$. Write $w=\mathrm{Ku}\,\vct{\omega}\cdot\vct{n}$, $s=\mathrm{St}/C_\perp^{(\mathrm{r})}$ and $h=\mathrm{St}/C_\parallel^{(\mathrm{r})}$. A subscript $j$ or brackets $[\,\cdot\,]_j$ denote the coefficient of $\mathrm{Ku}^j$ in the expansion. For $j=1,2$, Eqs.~\eqref{eq:case2_gov1}--\eqref{eq:case2_gov4} give
\begin{gather}
 \dot{\vct{x}}_j=\vct{v}_{j-1},\label{eq:q4motion}\\
 \dot{\vct{n}}_j=\vct{p}_j,\label{eq:q4orientation}\\
\dot{\vct{v}}_{j-1}=[\tens{D}(\vct{n})(\vct{u}-\vct{v})]_{j-1},\label{eq:q4velocity}\\
 h\dot{w}_j+w_j=[\vct{\Omega}\cdot\vct{n}]_{j-1}.\label{eq:q4spin}
\end{gather}
The transverse response follows from Eqs.~\eqref{eq:case2_gov2} and \eqref{eq:case2_gov4} for $j=1,2,3$:
\begin{equation}
 \dot{\vct{p}}_j+\frac{\vct{p}_j}{s}
 =\frac{[\vct{f}]_{j-1}}{s}
 +\big[(1-\Lambda)w\,\vct{n}\times\vct{p}-|\vct{p}|^2\vct{n}\big]_j.
 \label{eq:q4rotation}
\end{equation}
All unknowns in Eqs.~\eqref{eq:q4motion}--\eqref{eq:q4rotation} vanish at release except $\vct{v}_0(0)=\vct{u}(\vct{x}_0,0)$. With $\tens{A}_0(t)=\nabla\vct{u}(\vct{x}_0,t)$, the first-order solution is
\begin{equation}
 \vct{p}_1(t)=\frac{1}{s\tau}\int_0^t \mathrm{e}^{-(t-a)/(s\tau)}
 \vct{f}\big(\vct{n}_0,\tens{A}_0(a)\big)\,\mathrm{d}a.
 \label{eq:q4first}
\end{equation}
All derivatives below are evaluated at $\vct{x}_0$, with repeated Cartesian indices summed.
\begin{gather}
 \vct{u}_1=\tens{A}_0\vct{x}_1,\label{eq:q4u1}\\
 \tens{A}_1=(\vct{x}_1\cdot\nabla)\tens{A}_0,\label{eq:q4a1}\\
 \tens{A}_2=(\vct{x}_2\cdot\nabla)\tens{A}_0
 +\tfrac{1}{2} x_{1i}x_{1j}\partial_i\partial_j\tens{A}_0 .\label{eq:q4gradient}
\end{gather}
For $\mathrm{St}=0$, the same expansion applies directly to $\vct{v}=\vct{u}$ and $\vct{p}=\mathrm{Ku}\,\vct{f}$.

The velocity and its spatial derivatives at $\vct{x}_0$ form a Gaussian vector $\vct{Z}$ with components $Z_a=\partial^\alpha u_i(\vct{x}_0,t)$, where $a=(i,\alpha)$ and $|\alpha|\leq 3$. For $b=(j,\beta)$, the 462 conjugate pairs of Ornstein--Uhlenbeck modes in the periodic cube of side $2\pi$ give
\begin{gather}
 \overline{Z_a(t)Z_b(t^{\prime})}=C_{ab}\mathrm{e}^{-|t-t^{\prime}|/\tau},\label{eq:q4timecov}\\
 C_{ab}=\frac{1}{6(2\pi)^{3/2}}
 \sum_{\substack{\vct{k}\in\mathbb{Z}^3\\0<|\vct{k}|\leq 6}}
 \mathrm{e}^{-|\vct{k}|^2/2}
 (|\vct{k}|^2\delta_{ij}-k_i k_j)
 (\mathrm{i}\vct{k})^\alpha(-\mathrm{i}\vct{k})^\beta.\label{eq:q4cov}
\end{gather}
The gradient variance $G_{\ast}=\sum_{i,j}\overline{A_{ij}^2}$ is 5 for the continuous spectrum and 4.9999786 for the retained modes. For Fig.~\ref{fig:tumble} we therefore multiply the right-hand side of Eq.~\eqref{eq:age2} by $G_{\ast}/5$.

Write the coefficient equations as $\dot{\vct{Y}}=\vct{F}(\vct{Y},\vct{Z})$. Assign degree one to $\vct{Z}$ and degree $j$ to $\vct{x}_j$, $\vct{v}_{j-1}$, $\vct{n}_j$, $w_j$ and $\vct{p}_j$. The equations close on monomials $\vct{\phi}$ of weighted degree at most four. Starting from the two products in Eq.~\eqref{eq:quartic}, we retain the monomials generated by repeated application of
\begin{equation}
 \tens{L}\vct{\phi}=
 \left(\vct{F}\cdot\nabla_{\vct{Y}}-\vct{Z}\cdot\nabla_{\vct{Z}}
 +\sum_{a,b}C_{ab}\frac{\partial^2}{\partial Z_a\partial Z_b}\right)\vct{\phi}.
 \label{eq:q4generator}
\end{equation}
At fixed $\vct{n}_0$, the flow averages $\vct{m}=\overline{\vct{\phi}}$ then satisfy
\begin{equation}
 \dot{\vct{m}}=\tens{L}(\vct{n}_0)\vct{m}.\label{eq:q4moments}
\end{equation}
Odd initial moments vanish. Pairing the covariances in Eq.~\eqref{eq:q4cov} gives
\begin{equation}
 \overline{Z_a Z_b Z_c Z_d}=C_{ab}C_{cd}+C_{ac}C_{bd}+C_{ad}C_{bc}.
 \label{eq:q4wick}
\end{equation}
Define $\vct{c}_4$ by
\begin{equation}
 \vct{c}_4^{\mathsf{T}}\vct{\phi}=|\vct{p}_2|^2+2\vct{p}_1\cdot\vct{p}_3.
 \label{eq:q4projection}
\end{equation}
The uniform average over release orientations is then
\begin{equation}
 Q_4(t)=\frac{1}{4\pi}\int_{S^2}
 \vct{c}_4^{\mathsf{T}}\mathrm{e}^{(t/\tau)\tens{L}(\vct{n}_0)}
 \vct{m}(0\mid\vct{n}_0)\,\mathrm{d}\Omega_0 .
 \label{eq:q4explicit}
\end{equation}
For nonspherical particles FRA used eight Gauss--Legendre nodes in $\cos\theta_0$ and 16 equispaced azimuths. Figure~\ref{fig:tumble}(c) uses
\begin{equation}
 \langle Q_4\rangle_{[4\tau,8\tau]}=\frac{1}{4\tau}\int_{4\tau}^{8\tau} Q_4(t)\,\mathrm{d}t.
 \label{eq:q4average}
\end{equation}
\endgroup

\section{Stability boundaries in case 3}\label{app3}
\begingroup
\setcounter{equation}{0}
\renewcommand{\theHequation}{appendix.C.\arabic{equation}}

\subsection{Floquet analysis of spinning and tumbling}\label{app3:floquet}

We omit asterisks on dimensionless variables and set $\epsilon=\mathrm{St}^{-1}$, $\tens{A}=\vct{e}_x\vct{e}_y^{\mathsf{T}}$ and $\tens{E}=(\tens{A}+\tens{A}^{\mathsf{T}})/2$. FRA eliminated the position of $G$ by using the relative velocity $\vct{w}=\vct{u}_G-\tens{A}\vct{x}_G$. Equations~\eqref{eq:motion1}--\eqref{eq:inertia} become
\begin{gather}
 \vct{s}=\vct{w}+k_d(\tens{A}\vct{b}-\vct{\omega}\times\vct{b}),\label{eq:intrinsic}\\
 \dot{\vct{w}}=-\tens{A}\vct{w}-\epsilon\tens{K}\vct{s},\label{eq:massslip}\\
 \dot{\tens{R}}=\vct{\omega}\times\tens{R},\label{eq:kinrotation}\\
 \frac{\mathrm{d}}{\mathrm{d}t}(\tens{J}\vct{\omega})=\epsilon\vct{\mathcal{T}},\label{eq:labmomentum}\\
 \vct{\mathcal{T}}=\tens{D}
 \big[-\vct{e}_z/2-\vct{\omega}+\Lambda\vct{n}\times(\tens{E}\vct{n})\big]
 +k_d\vct{b}\times(\tens{K}\vct{s}),\label{eq:labtorque}
\end{gather}
where $\tens{K}=(12/\lambda)\tens{R}\tens{K}^{\prime}\tens{R}^{\mathsf{T}}$, $\tens{J}=\tens{R}\tens{I}^{\prime}_G\tens{R}^{\mathsf{T}}/(mr_p^2)$. The drag opposes the slip $\vct{s}$, hence the positive moment term in Eq.~\eqref{eq:labtorque}. Both resistance tensors have the form
\begin{equation}
 \tens{X}=X_e\tens{I}+(X_n-X_e)\vct{n}\vct{n}^{\mathsf{T}},
 \qquad \tens{X}\in\{\tens{K},\tens{D}\}.
 \label{eq:axisresistance}
\end{equation}
For an oblate spheroid, put $q=\sqrt{1-\lambda^2}$ and $\varphi=\arccos\lambda$. The shape factors are $\chi=2\varphi/q$, $\alpha=\beta=(\varphi-\lambda q)/q^3$ and $\gamma=2/\lambda-2\alpha$. The corresponding coefficients are
\begin{gather}
 (K_e,K_n)=\frac{12}{\lambda}
 \left(\frac{1}{\chi+\alpha},\frac{1}{\chi+\lambda^2\gamma}\right),\label{eq:shearcoeff}\\*
 (D_e,D_n)=\frac{4}{\lambda}
 \left(\frac{1+\lambda^2}{\beta+\lambda^2\gamma},\frac{1}{\alpha}\right).\label{eq:rotcoeff}
\end{gather}

Let $\theta$ be the azimuth of $\vct{b}$ in S and of $\vct{n}$ in T, with $\Omega=\dot{\theta}$. FRA used shooting to find $(w_x,w_y,\Omega)$ in S and $\Omega$ in T that return to their initial values after one revolution of period
\begin{equation}
 P=\int_0^{-2\pi}\frac{\mathrm{d}\theta}{\Omega(\theta)}.
 \label{eq:baseperiod}
\end{equation}
To allow out-of-plane disturbances, write $\delta\tens{R}=\vct{\eta}\times\tens{R}$ and $\vct{z}=(\vct{\eta},\delta\vct{w},\delta\vct{\omega})$. Linearisation of Eqs.~\eqref{eq:intrinsic}--\eqref{eq:labtorque} at fixed time gives $\dot{\vct{z}}=\tens{L}(t)\vct{z}$, with $\dot{\vct{\eta}}=\vct{\omega}\times\vct{\eta}+\delta\vct{\omega}$. With $\tens{\Phi}(0)=\tens{I}_9$, the return matrix $\tens{\Phi}(P)$ follows from
\begin{equation}
 \dot{\tens{\Phi}}=\tens{L}(t)\tens{\Phi}.
 \label{eq:variational}
\end{equation}
A time shift generates the neutral direction $\vct{g}=(\vct{\omega},\dot{\vct{w}},\dot{\vct{\omega}})_{t=0}$. For $k_d>0$, let the columns of $\tens{W}$ form an orthonormal basis of $\vct{g}^{\perp}$. The eight transverse Floquet multipliers and the largest growth rate are
\begin{gather}
 \{\mu_j\}_{j=1}^{8}=\operatorname{spec}\big(\tens{W}^{\mathsf{T}}\tens{\Phi}(P)\tens{W}\big),\label{eq:floquet}\\
 \gamma_{\mathrm{F}}=P^{-1}\log\max_j|\mu_j| .\label{eq:floquetrate}
\end{gather}
At $\mathrm{St}=30$ and $k_d=0.33$, the largest moduli are 0.845 for S and 0.900 for T. Both orbits attract nearby trajectories.

With increasing $k_d$, $\gamma_{\mathrm{F}}$ crosses zero upwards for S and downwards for T. FRA bracketed each root in $[k_{d,i}^-,k_{d,i}^+]$ ($i=\mathrm{S},\mathrm{T}$) to within $2.5\times10^{-4}$. At either endpoint, refinement and comparison of the $\vct{w}$ and $\vct{s}$ formulations gave an estimated map error below one fifth of $\min_j\bigl\lvert\lvert\mu_j\rvert-1\bigr\rvert$. Brent's method refined the roots to an absolute tolerance of $10^{-9}$ (Fig.~\ref{fig:shear}b). The outermost brackets at each $\mathrm{St}$ give the limits in Fig.~\ref{fig:shear}(c):
\begin{equation}
 k_{d,\mathrm{S}}^- - k_{d,\mathrm{T}}^+\leq\Delta k_d\leq k_{d,\mathrm{S}}^+ - k_{d,\mathrm{T}}^- .
 \label{eq:widthbracket}
\end{equation}

\subsection{Large-inertia expansion of the neutral tilt}\label{app3:width}

At $k_{\ast}=k_{d,0}=\sqrt{(1-\lambda^2)/5}$, the equal moments about $x^{\prime}$ and $z^{\prime}$ permit torque-free rotation about any axis in their plane. On each of FRA's branches we follow the periodic tilt with multiplier $+1$, assuming $\Omega\ne0$ and no earlier instability.

Let $\vct{r}=(\cos\theta,\sin\theta,0)$ and $\vct{\ell}=\vct{e}_z\times\vct{r}$. The pair $(\vct{r},\vct{e}_z)$ is $(\vct{b},\vct{n})$ in S and $(\vct{n},\vct{b})$ in T. Write $\delta=k_d^2-k_{\ast}^2$, $\sigma_{\mathrm{S}}=1$ and $\sigma_{\mathrm{T}}=-1$. By Eq.~\eqref{eq:inertia}, $J_z-J_r=-\sigma_i\delta$ in units of $mr_p^2$. At $\delta=0$, $(J_r,J_\ell,J_z)=(J,H,J)$ with $J=(1+\lambda^2)/5$ and $H=J-k_{\ast}^2$.

A tilt $\vct{h}=h_r\vct{r}+h_\ell\vct{\ell}$ changes the three axes to $\vct{r}+h_r\vct{e}_z$, $\vct{\ell}+h_\ell\vct{e}_z$ and $\vct{e}_z-\vct{h}$. Let $\xi,\eta$ be the first two components of angular velocity in these axes and $\mathcal{M}_r,\mathcal{M}_\ell$ the corresponding variations of $\vct{\mathcal{T}}$. Here primes denote $\mathrm{d}/\mathrm{d}\theta$. The linearised equations are
\begin{gather}
 \Omega h_r^{\prime}=\Omega h_\ell-\eta,\label{eq:tilt}\\
 \Omega h_\ell^{\prime}=\xi-\Omega h_r,\label{eq:tiltl}\\
 J_r\Omega\xi^{\prime}=(J_\ell-J_z)\Omega\eta+\epsilon\mathcal{M}_r,\label{eq:tiltx}\\*
 J_\ell\Omega\eta^{\prime}=-\sigma_i\delta\,\Omega\xi+\epsilon\mathcal{M}_\ell.\label{eq:tilty}
\end{gather}
Normalise the tilt by $\langle\xi\rangle_\theta=1$, where $\langle\,\cdot\,\rangle_\theta$ is a uniform average in $\theta$ over $2\pi$. Periodicity of $\eta$ in Eq.~\eqref{eq:tilty} requires
\begin{equation}
 \sigma_i\delta=\epsilon\left\langle\frac{\mathcal{M}_\ell}{\Omega}\right\rangle_\theta.
 \label{eq:tiltmean}
\end{equation}

Expand each variable as $f=f_0+\epsilon f_1+\cdots$. The mean torque balance gives $\Omega_0=-1/2$ and $\langle\Omega_1\rangle_\theta=0$. With $U_{\mathrm{S}}=k_{\ast}^2 K_e$ and $U_{\mathrm{T}}=D_e\Lambda$, the base orbits at $k_{\ast}$ satisfy
\begin{gather}
 \Omega_1=-\frac{U_i}{2J}\sin 2\theta,\label{eq:basecorr}\\
 \vct{w}_{\mathrm{S},1}=K_e k_{\ast}(-3\cos\theta,\sin\theta,0).\label{eq:baseslip}
\end{gather}
Here $\vct{w}_{\mathrm{S},0}=\vct{0}$ and $\vct{w}_{\mathrm{T}}=\vct{0}$. The tilt repeats after a half-turn in the rotating basis. Its leading solution is $(\xi_0,\eta_0,h_{r,0},h_{\ell,0})=(1,0,-2,0)$. Putting $V_{\mathrm{S}}=U_{\mathrm{T}}$, $V_{\mathrm{T}}=U_{\mathrm{S}}$ and $Q=k_{\ast}^2 K_n-D_e\Lambda$, we obtain
\begin{gather}
 \mathcal{M}_{r,0}=-V_i\cos 2\theta,\label{eq:torque0}\\
 \mathcal{M}_{\ell,0}=-\sigma_i Q\sin 2\theta.\label{eq:torque0l}
\end{gather}
The mean in Eq.~\eqref{eq:tiltmean} therefore vanishes at leading order and $\delta=O(\epsilon^2)$. The first-order solution of Eqs.~\eqref{eq:tilt}--\eqref{eq:tilty} is
\begin{gather}
 (\xi_1,\eta_1)=(X_i\sin 2\theta,Y_i\cos 2\theta),\label{eq:firsttilt}\\
 (h_{r,1},h_{\ell,1})=(R_i\sin 2\theta,N_i\cos 2\theta),\label{eq:firstaxes}
\end{gather}
with coefficients
\begin{gather}
 Y_i=-\frac{\sigma_i Q}{H},\label{eq:tiltY}\\
 X_i=\frac{(H-J)Y_i+2V_i}{2J},\label{eq:tiltX}\\
 R_i=\frac{4Y_i+2X_i-2U_i/J}{3},\label{eq:tiltR}\\
 N_i=2(R_i-Y_i).\label{eq:tiltN}
\end{gather}

In S, put $v=\delta w_z$ and $\vct{a}=\vct{w}_{\mathrm{S}}+k_{\ast}\tens{A}\vct{r}$. The slip $s_n$ along the tilted symmetry axis determines the vertical drag and torque:
\begin{gather}
 s_n=v+k_{\ast}\eta-\vct{h}\cdot\vct{a},\label{eq:verticaltilt}\\
 \Omega v^{\prime}=-\epsilon Z,\label{eq:verticalv}\\
 Z=K_n s_n+K_e\vct{h}\cdot(\vct{a}-k_{\ast}\Omega\vct{\ell}),\label{eq:verticaldrag}\\
 \mathcal{M}_\ell=-D_e(\eta+h_\ell/2+\Lambda\vct{h}\cdot\tens{E}\vct{r})-k_{\ast} K_n s_n.\label{eq:verticalmoment}
\end{gather}
Periodicity requires $\langle Z/\Omega\rangle_\theta=0$. Thus $v_0=0$, $Z_0=(K_n-K_e)k_{\ast}\sin 2\theta$ and
\begin{equation}
 \langle Z_1\rangle_\theta=\frac{(K_n-K_e)k_{\ast}U_{\mathrm{S}}}{2J}.\label{eq:dragmean}
\end{equation}

In T, $\vct{v}=\delta\vct{w}$ lies in the shear plane and reverses after a half-turn. The slip perturbation $\vct{d}$ and torque satisfy
\begin{gather}
 \vct{d}=\vct{v}+k_{\ast}(\xi\vct{\ell}-\eta\vct{r}-\tens{A}\vct{h}),\label{eq:planartilt}\\
 \Omega\vct{v}^{\prime}+\tens{A}\vct{v}=-\epsilon\tens{K}\vct{d},\label{eq:planarv}\\
 \mathcal{M}_\ell=D_e(-\eta-h_\ell/2+\Lambda\vct{h}\cdot\tens{E}\vct{r})+k_{\ast}K_n\vct{r}\cdot\vct{d}.\label{eq:planarmoment}
\end{gather}
The half-turn condition gives $\vct{v}_0=\vct{0}$ and $\vct{d}_0=k_{\ast}(\sin\theta,\cos\theta,0)$. The first-order radial response is
\begin{equation}
 \langle\vct{r}\cdot\vct{v}_1\rangle_\theta=-k_{\ast}(K_n+K_e).\label{eq:radialmean}
\end{equation}

With $F_i=(R_i+N_i)/4$, Eqs.~\eqref{eq:verticalmoment} and~\eqref{eq:planarmoment} give the mean torque corrections $M_i=\langle\mathcal{M}_{\ell,1}\rangle_\theta$:
\begin{gather}
 M_{\mathrm{S}}=(k_{\ast}^2K_e-D_e\Lambda)F_{\mathrm{S}}+2k_{\ast}^2K_e^2
 -\frac{k_{\ast}^2(K_n-K_e)U_{\mathrm{S}}}{2J},\label{eq:torque1}\\
 M_{\mathrm{T}}=-QF_{\mathrm{T}}-k_{\ast}^2K_n(K_n+K_e).\label{eq:torque1T}
\end{gather}
Expanding $1/\Omega$ in Eq.~\eqref{eq:tiltmean} gives
\begin{equation}
 \sigma_i\delta
 =\epsilon^2\left(\frac{M_i}{\Omega_0}
 -\frac{\langle\Omega_1\mathcal{M}_{\ell,0}\rangle_\theta}{\Omega_0^2}\right)+o(\epsilon^2).
 \label{eq:neutralbalance}
\end{equation}
Equations~\eqref{eq:basecorr} and \eqref{eq:torque0l} give $\langle\Omega_1\mathcal{M}_{\ell,0}\rangle_\theta=\sigma_i U_i Q/(4J)$. With $\delta=k_{d,i}^2-k_{\ast}^2$, the two boundaries satisfy
\begin{gather}
 k_{d,i}=k_{\ast}+c_i\,\mathrm{St}^{-2}+o(\mathrm{St}^{-2}),\label{eq:shift}\\
 c_i=\frac{-2\sigma_i M_i-U_i Q/J}{2k_{\ast}}.\label{eq:shiftcoeff}
\end{gather}
For $\lambda=2/3$, $c_{\mathrm{S}}=75.44$ and $c_{\mathrm{T}}=-98.73$. Their difference gives the large-inertia prediction $\Delta k_d\sim174.17\,\mathrm{St}^{-2}$.

An independent integration using laboratory-frame angular momentum reproduced FRA's roots to within $10^{-8}$ at $\mathrm{St}=350$ and 500. At $\mathrm{St}=1000$, 2000 and 4000, we obtained $\mathrm{St}^2\Delta k_d=173.43$, 173.98 and 174.12, respectively. At each crossing, one multiplier passed through $+1$, and the other seven transverse multipliers remained inside the unit circle. Fitting the 14 widths in Fig.~\ref{fig:shear}(c) over $200\leq\mathrm{St}\leq500$ gives a log--log slope of $-1.91$, while fixing the slope at $-2$ gives a prefactor of 166 in \S\ref{sec331}.
\endgroup
\clearpage

\section{Instructions and execution records}\label{app:research}
\begingroup
\hypersetup{linkcolor=black,citecolor=black,urlcolor=black}

\subsection{Case 1: shape dependence of electrophoretic mobility}
\label{app:research1}

\begin{humanbox}{1}{at 0}
How does a small departure from spherical shape change the electrophoretic motion of a weakly charged insulating colloidal particle when the Debye length is not restricted to either extreme?

Assume uniform zeta potential, a weak field, linear screening and no slip in an unbounded electrolyte. Neglect inertia, ionic advection, and surface conduction. Start with a general shape perturbation and use only the two supplied papers.
\end{humanbox}

\begin{agentbox}
\milestone{Derived the mobility tensor for a general shape perturbation.}
\milestone{Isolated the quadrupolar contribution and evaluated it within $0.01 \leq \kappa a \leq 100$.}
\end{agentbox}

\begin{humanbox}{2}{at 4.1}
You may now consult other papers except the withheld study. Test equal-volume prolate and oblate spheroids in axial, transverse, and oblique fields.
\end{humanbox}

\begin{humanbox}{3}{at 9.2}
Compare the four shapes obtained by setting $\varepsilon c_2=\pm0.2$ and $\varepsilon c_3=0$ or $0.25$. How does adding $P_3$ change the mobility and the auxiliary flow?
\end{humanbox}

\begin{humanbox}{4}{at 13.0}
Check that the numerical errors are small enough to resolve the differences. Plot only exterior streamlines. Revise the paper and have it independently reviewed.
\end{humanbox}

\begin{agentbox}
\milestone{Verified both principal mobilities on equal-volume spheroids.}
\milestone{Found that $P_3$ changes the auxiliary flow but leaves the first-order mobility unchanged.}
\end{agentbox}

\clearpage
\subsection{Case 2: tumbling of small spheroids in random flows}
\label{app:research2}

\begin{humanbox}{1}{at 0}
How do particle shape, particle inertia, and the correlation time of the flow affect the tumbling of small spheroids? Derive a theory for the mean-square tumbling rate and test it in a three-dimensional incompressible Gaussian random flow.

Adapt the supplied Eulerian--Lagrangian solver and use the 128-core server. Run one flow for each of the three Kubo numbers $\mathrm{Ku}=0.1$, 1, and 10. In each flow, release $10000$ particles of each of the 20 prescribed types (including five with $\mathrm{St}=0$). Aim to complete the study, including the simulations, in about 24~h. Run a pilot calculation and let me review the proposed duration and computation cost before you start the full simulations.

Use only literature first made public before 2014. Exclude the paper selected for the blind study and its preprints.
\end{humanbox}

\begin{agentbox}
\milestone{Derived the dependence of the tumbling rate on the time since release.}
\milestone{Adapted the solver, measured the cost of the pilot runs, and proposed following each particle for eight correlation times.}
\end{agentbox}

\begin{humanbox}{2}{at 2.7}
Proceed with the proposed duration of $8\tau$. Use $\mathrm{St}=m/(6\pi b\mu\tau)$, where $b$ is the transverse semi-axis. For the 15 types with finite inertia, use the same five nonzero Stokes numbers at each of the three aspect ratios. Run the three flows concurrently. Compare theory and simulation over the same time intervals. Which particles have reached a steady state?
\end{humanbox}

\begin{humanbox}{3}{at 14.7}
Evaluate the fourth-order correction for nonspherical particles at finite times. Use the same normalisation and averaging interval as in the simulations. How does this correction affect the tumbling rate?
\end{humanbox}

\begin{humanbox}{4}{at 15.2}
Calculate the third-order correlations of the velocity gradients along particle trajectories. Keep the time lags in the same order in the theory and the simulations. How does the flow history affect the instantaneous tumbling rate?
\end{humanbox}

\begin{agentbox}
\milestone{Calculated $Q_4(t)$ from the Gaussian flow covariance and resolved the cancellation between its two contributions.}
\milestone{Obtained $Q_2\propto\mathrm{St}^{-2}$ at fixed time and $Q_2\propto\mathrm{St}^{-1}$ in the steady state at large inertia.}
\milestone{Tested the predictions for all 15 finite-inertia particle types at $\mathrm{Ku}=0.1$ (Fig.~\ref{fig:tumble}).}
\end{agentbox}

\clearpage
\subsection{Case 3: dynamics of an eccentric oblate in shear flow}
\label{app:research3}

\begin{humanbox}{1}{at 0}
Can stable spinning and stable tumbling coexist for a heavy eccentric oblate spheroid in unbounded simple shear? Displace its mass centre along an equatorial radius at fixed shape and mass. Retain particle inertia and neglect gravity and fluid inertia.

Study $0\leq k_d\leq3/8$, $1\leq\mathrm{St}\leq500$ and $0.1\leq\lambda\leq0.9$. Map the regimes at $\lambda=2/3$. How do the means and amplitudes of the centroid velocity and angular velocity differ from those of a homogeneous spheroid? Where do they reach their extrema?
\end{humanbox}

\begin{agentbox}
\milestone{Found two stable modes at the same particle parameters by varying the initial orientation.}
\milestone{Showed that eccentricity changes the stability of the tumbling orbit while leaving the orbit unchanged.}
\milestone{Predicted and verified a maximum spin-rate amplitude near $\mathrm{St}=19.3$ for small $k_d$.}
\milestone{Refined the sampling around $k_{d,0}=1/3$ to locate both stability boundaries.}
\end{agentbox}

\begin{humanbox}{2}{at 30.6}
Trace both boundaries at $\lambda=2/3$ through the gaps at low and moderate $\mathrm{St}$. Distinguish a loss of orbital stability from a change in the outcome of one release. What sets the limiting boundary at large $\mathrm{St}$? Derive the leading correction and test it at Stokes numbers set aside for this purpose.
\end{humanbox}

\begin{agentbox}
\milestone{Traced both boundaries by Floquet analysis and checked them against the full equations of dynamics.}
\milestone{At $k_d=3/8$, found that tumbling becomes stable at $\mathrm{St}\simeq9.16$ and spinning loses stability at $\mathrm{St}\simeq12.7$.}
\milestone{Resolved the narrowing of the bistable regime up to $\mathrm{St}=500$ and linked its limiting boundary to two equal principal moments of inertia.}
\end{agentbox}

\subsection{Records of resource usage}
\label{app:research4}
\begin{table}[!htbp]
\renewcommand{\theHtable}{appendix.\arabic{table}}
\NextLinkTarget{obj-resources}
\caption{Models and estimated token usage. The cached fractions refer to input tokens, and the relatively low cached input in case 2 is possibly attributed to calling an API.}
\label{tab:resources}
\centering
\small
\setlength{\tabcolsep}{3pt}
\renewcommand{\arraystretch}{1.13}
\begin{tabular*}{\linewidth}{@{\extracolsep{\fill}}cccc@{}}
\toprule
Case & Model and reasoning effort & Tokens (millions) & Cached input (\%)\\
\midrule
case 1 & GPT-6.1 Sol (High) & 344.85 & 97.7\\
[3pt]
case 2 & GPT-6.1 Sol (High) & 224.30 & 95.1\\
[3pt]
case 3 & \begin{tabular}[c]{@{}c@{}}GPT-6 Astra (Max)\\GPT-6.1 Sol (High, Max)\end{tabular}
  & 506.79 & 97.0\\
\bottomrule
\end{tabular*}
\end{table}

\endgroup

\end{appendices}

\end{document}